# Defining fragility for a pre-specified mixed model for repeated measures: a stress test and its operating characteristics

Adam J. Sullivan*

*Biostatistics, Capricor Therapeutics, San Diego, CA, USA*

*Corresponding author: Adam J. Sullivan, asullivan@capricor.com, ORCID 0000-0002-9429-3611

## *Abstract*

A pre-specified mixed model for repeated measures carries many decisions. When a change to one of them takes a confirmatory result across the significance threshold, the estimated benefit may have changed, or it may have become less precise. We describe a stress test and the R package, ballast, that runs it. We refit the model under families of alternative analyses and patient and site deletions, and place the refits against the pre-specified estimate, confidence interval and p-value. We call a result fragile if a counted estimate leaves that interval, sensitive if a refit crosses the significance threshold without an interval exit, and robust otherwise. The counting rule and families can be specified before unblinding. The method grew out of questions raised during an advisory committee discussion of a phase 3 trial in Duchenne muscular dystrophy, and we illustrate it on two public trials. In 6,000 simulated trials without a planted defect, two significant results were labeled fragile. In an extended null run, none of 94 chance findings was labeled fragile under the light families; 38% were labeled robust. Among significant trials with an effect at one site or an omitted, imbalanced baseline covariate, 64% to 98% were labeled fragile, in each case on the refit addressing that mechanism. Under selective dropout, the reference-based refits more often crossed the significance threshold than left the interval.

# ***1. Introduction***

## *1.1 Background*

Suppose a trial reports that patients on a new treatment improved by 5.0 points more than patients on placebo, with a p-value of 0.03. A second analysis of the same patients gives a p-value of 0.06, and the result is called fragile. The p-value can rise in two ways (Figure 1A). The estimate can fall while its precision stays the same, or the estimate can stay at 5.0 points while its interval widens. In the first case the second analysis found a smaller benefit. In the second it found the same benefit and measured it less precisely. The two p-values alone do not show which case applies.

In this paper a result is sensitive if a re-analysis takes the p-value across 0.05 while the estimate stays inside the original 95% interval, fragile if the estimate leaves that interval, and robust if neither happens (Figure 1B). Both cases above are sensitive.

The fragility index is the smallest number of patients whose outcome would have to change for a significant result to lose significance (Walsh et al. 2014; Caldwell, Youssefzadeh and Limpisvasti 2021 for continuous outcomes). In the terms used here it measures sensitivity: it counts what it takes to move the p-value across 0.05 and says nothing about whether the estimate moved (Carter, McKie and Storlie 2017; Potter 2020). A result with a low fragility index can still be one whose estimate no re-analysis moves outside its original interval.

In public discussions of clinical trials, including advisory committee meetings, a result is often called fragile, dependent on one or two patients, or sensitive to how missing data were imputed. These statements are made without a shared definition that separates a loss of precision from a change in the estimated benefit. The method grew out of re-analyses we carried out in response to such statements about a phase 3 trial in Duchenne muscular dystrophy, which are reported separately (Sullivan, Hogan and Garis 2026). Those re-analyses were chosen after the result was known. The stress test described here lets a trial team list its re-analyses, and the label rates to expect, before the data are unblinded.

## *1.2 Related work*

Sensitivity analyses under the ICH E9(R1) addendum (ICH 2019) vary the missing-data assumption for a given estimand, through reference-based multiple imputation (Carpenter, Roger and Kenward 2013) and delta-adjusted tipping points. The fragility index was defined for binary outcomes and has been generalized with a greedy search over sufficiently likely modifications (Baer et al. 2021). Multiverse analysis (Steegen et al. 2016) and specification-curve analysis (Simonsohn, Simmons and Nelson 2020) enumerate the analyses a researcher could reasonably have run and show the distribution of their results. They were built for observational psychology, where no analysis is privileged and every specification is treated as equally plausible. Influence diagnostics for mixed models measure each subject’s effect on the estimates. The vibration of effects (Patel, Burford and Ioannidis 2015) describes how an association moves across model choices in observational data.

In a confirmatory trial, one analysis was pre-specified, reviewed and powered. We ask whether a defensible alternative would have changed its conclusion. The separate tools fit the model, impute missing outcomes, measure influence or draw a specification curve. What we needed was a way to run those analyses against one result from one plan. The plan says what counts as a re-analysis, distinguishes a change in the estimate from a crossing of the significance threshold, and can be run on simulated trials before the trial begins.

## ***2. The stress test***

### *2.1 Setting and notation*

Consider a two-arm randomized trial with a continuous outcome at visits 1 to V after baseline, analyzed by a pre-specified MMRM with fixed effects for covariates, treatment, visit and treatment by visit, and a within-subject covariance estimated by restricted maximum likelihood. The pre-specified result is the treatment contrast at the contrast visit, usually V, formed from least-squares means: its estimate, standard error, two-sided 95% confidence interval with degrees of freedom from a stated method, and p-value. Everything that follows is relative to these four numbers. We handle trials with more than two arms one contrast at a time, and we treat other contrast visits as a supplementary family.

A refit is any analysis that produces a comparable contrast. Some refits change the model, some change the data the pre-specified model is fitted to, and some change the estimator. We score all of them the same way; a test that returns no comparable estimate, such as a rank test, enters only the significance summary.

### *2.2 Families of re-analyses*

A family is a set of refits that change one decision and keep every other decision at its pre-specified value. Table 1 lists the families the package provides, grouped by what they vary.

The crossed grid of covariance structure, covariate set and degrees-of-freedom method is a specification curve (Simonsohn, Simmons and Nelson 2020) restricted to choices an analysis plan could have named. Re-randomization permutes treatment labels within the randomization strata and refits the pre-specified model. For complete cases the report states which visits define eligibility: requiring every visit and requiring only the contrast visit retain different patients. The standard plan draws this refit but does not count it (Section 4.2). Section S1 gives the full inventory.

The deletion search (Section 2.8) and any continuous data curve are searches rather than families; we report their refits but do not count them. For a pre-specified result that is not significant, a direction report lists the refits that reverse the sign of the estimate, those that leave the interval, and the number of patients the ranked deletion search removes before the direction reverses.

**Table 1.** Families of re-analyses: what each varies, its role, whether its refits are counted, and its setting in the standard stress test of Section 2.10.

| Family | Varies | Keeps | Role | Counted | Standard stress test |
| --- | --- | --- | --- | --- | --- |
| Covariance structure | within-subject covariance | data, fixed effects, inference | sensitivity | yes | seven structures |
| Inference | df method, variance estimator | data, model | sensitivity | yes | six methods |
| Covariate set | fixed-effect covariates | data, covariance, inference | sensitivity | yes | each dropped, all dropped |
| LS-mean weighting | weights over class covariates | everything else | sensitivity | yes | both |
| Specification grid | crossed model choices | data | sensitivity | yes, duplicates once | not included |
| Leave-one-out | one subject or one group removed | model | sensitivity | yes, as deletions | every subject; every group if declared |
| Alternative data set | handling of contested records | model | supplementary | yes | not included |
| Population | analysis set | model | supplementary | yes | not included |
| Re-randomization | treatment labels | model, data | sensitivity | yes (one refit) | 2,000 permutations within strata |
| Delta-adjusted | shift on | model | sensitivity | delta zero | declared grid, 25 |

| Family | Varies | Keeps | Role | Counted | Standard stress test |
| --- | --- | --- | --- | --- | --- |
| MI | imputed active values | | | only | imputations |
| Reference-based MI | missing-data assumption | model | sensitivity | yes | four assumptions, 25 imputations |
| Estimator class | the estimator | data | sensitivity | yes | included; site random intercept and cLDA if declared; complete cases drawn, not counted |
| Rank tests | the test | data | sensitivity | yes, significance only | not included |
| Intercurrent-event strategy | the estimand for named patients | model | supplementary | yes | three strategies, if patients are named |
| Other visits | the contrast visit | model, data | supplementary | yes | not included |
| Deletion search | subjects removed, greedy or ranked | model | diagnostic | no | significance, to five removals |
| Data curve | a continuous data change | model | diagnostic | no | not included |

### *2.3 Sensitivity and supplementary roles*

ICH E9(R1) (ICH 2019) distinguishes a sensitivity analysis, which keeps the estimand and varies an assumption or a modeling choice, from a supplementary analysis, which targets a different estimand. We give every refit in the census a role (Table 1). We report the summary of Section 2.6 twice, over all counted refits and over the sensitivity refits alone, so that the reader can tell whether a result depends on an analytic choice within the estimand or on the estimand itself. The roles are the package’s defaults. Whether a given member of a family addresses the same question as the pre-specified analysis is for the analyst to check; a complete-case analysis under heavy dropout, or a rank test, may not.

### *2.4 Scoring*

We score each counted refit against the pre-specified result on five things: the estimate as a percentage of the pre-specified estimate; the shift in pre-specified standard errors; whether the estimate lies in the pre-specified interval; whether it has the same sign; and whether its p-value crosses alpha. The percentage is undefined when the pre-specified estimate is zero and unstable when it is near zero, so the shift in standard errors is the one we suggest focusing on. We use the pre-specified interval as the reference because an alternative whose estimate the pre-specified analysis would itself have called implausible is the alternative that changes the conclusion. An exit is a descriptive comparison against that interval, not a test of the difference between two correlated estimates, and it does not say which analysis is right. Section S6 of the supplement gives the algebraic relationship between a significance crossing and an interval exit, together with a two-visit derivation showing when a working covariance changes the limiting contrast under dropout.

### *2.5 The display*

When we show the results of a stress test to a clinical or regulatory reader, they ask three questions. Did any re-analysis favor the other arm? Did any leave the pre-specified interval? How many crossed the significance threshold, and which ones? We built the display around those questions: the first two can be answered by eye and the third is one panel away. Figure 2 shows it on two published trials—duloxetine in major depression (Goldstein et al. 2004; Gower-Page, Noci and Wolbers 2022) and didanosine versus zalcitabine in advanced HIV (Abrams et al. 1994)—examined in Section 4.

Each result has one panel. We draw the pre-specified estimate and its 95% interval, mark no difference with a line, and place each counted re-analysis at its estimate, grouped into rows by what was changed (Figure 2; the package’s default plot instead colors statistical and data-handling decisions and places patient and site-group deletions in a strip beneath, as in Figures S2 to S4). A dot beyond zero favors the other arm; a dot beyond an interval limit is an exit. If a clinically meaningful change has been agreed, a labeled line shows which estimates clear it. Rank tests return no estimate and appear in the caption rather than on the axis.

Three companion panels show the cumulative distribution of census p-values, the leave-one-out p-values against the pre-specified value on a log scale, and a forest plot of supplementary estimates and intervals with each estimand named. The diagonal on the cumulative plot is a reference line, not a null distribution for the correlated refits of one trial. The tables give the refit, family, role and counted status behind each dot.

### *2.6 Summary labels*

The package summarizes a census in one word with a separate flag. We call a result *fragile* if some counted refit, an alternative analysis or a deletion, lands outside the pre-specified 95% interval; otherwise sensitive if some counted refit crosses alpha; otherwise *robust*. The labels describe the counted analyses, not every analysis that could have been run. Separately, we flag the pre-specified result as *marginal* when its p-value lies within a band around alpha, by default (alpha/2, 2 alpha), which for alpha = 0.05 is (0.025, 0.10).

Near alpha, a small change in the estimate or its standard error can take a p-value across the threshold. Section 5 measures how often at least one counted refit crosses under a given family set. Fragility asks a different question: did any counted estimate leave the pre-specified interval? We keep the marginal flag separate so that a reader can see how near the threshold the result was before anything changed.

We set the bar for the sensitive label deliberately low. One crossing in two hundred counted refits is enough when no refit has left the interval, and the report names the refit, so that a reader can judge whether it was a single-patient deletion at $p = 0.03$ or a change of estimator at $p = 0.01$.

A change of sign does not make a result fragile on its own either. When the pre-specified result is not significant, the p-value has already said that the estimate cannot be distinguished from no difference, and a refit on the other side of zero adds nothing to that. An earlier version of the package counted a reversed direction as fragile, labeled most null results fragile for that reason, and we dropped it. A sign change that also leaves the interval is fragile; a sign change inside it is listed in the direction report.

### *2.7 Counting rule*

The number of alternative analyses in a census is a figure reviewers read, and it is not well defined unless a rule defines it. We apply the following. A refit that reproduces the pre-specified analysis exactly is not counted. A specification reached by two families, meaning the same estimate, standard error, degrees of freedom and number of observations, is counted once; matching output is the software’s test, and it does not by itself prove two specifications equivalent. Tipping-point grids, the deletion search and data curves are searches and are not counted, though the delta-zero multiple-imputation analysis is. Deletions are counted but summarized separately from alternative analyses, because their number depends on the sample size and not on the analyst. Refits that do not converge are reported and not counted.

We first described the re-analyses of the motivating trial (Sullivan, Hogan and Garis 2026) as 1,083 analyses and, under this rule, as 360 alternative analyses and 553 deletions. The software applies the rule, and the census lists every refit with its counted status so that the count can be audited.

### *2.8 Deletion search*

A greedy search removes, at each step, the subject whose removal moves the result furthest toward the target. A ranked search removes subjects in order of their single-deletion influence. The target can be loss or gain of significance, departure from the pre-specified interval, or reversal of direction. This is an analog of the fragility index for a continuous longitudinal endpoint: the unit is a patient removed, and the target need not be significance. If five removals reach the target, five suffice; fewer might have done it. If the search stops at five without reaching it, another subset might still do so. The search tells us which patients influence the result, not whether their data should have been excluded.

### *2.9 Pre-specification*

Before unblinding, the analyst specifies the families and their settings in a plan. Printing it gives the SAP text: the reference analysis, families, counting rule, labels and reporting. The run log records the MD5 hash of that text, the seed and the software versions. The hash shows which plan was run, not when it was written; that requires a dated copy of the plan.

### *2.10 The standard stress test*

Table 1 gives the standard stress test. An analysis plan can name it and list any departures.

The set follows from Section 5: the model-choice families show whether the result depends on a statistical decision, the deletion family picks up heavy tails and planted defects, the reference-based family picks up informative dropout, where a stress test without it would have called many significant results robust, and the estimator class and the re-randomization test ask whether the conclusion depends on the MMRM at all. Its cost is a higher sensitive rate when dropout is ignorable, because jump to reference is conservative by construction, so the report attributes each crossing to its family, and a crossing by jump to reference alone reads as dependence on the missing-data assumption rather than as a defect of the analysis.

## ***3. Implementation and validation***

### *3.1 The ballast package*

We implemented the stress test in the R package ballast, version 0.7.4 (Sullivan 2026). Fitting uses the mmrm R package (Sabanés Bové et al. 2024) with the conventions of SAS PROC MIXED, because the pre-specified analysis of a confirmatory trial is usually a SAS analysis and the stress test must reproduce it exactly before changing it. The SAS Kenward-Roger adjustment corresponds to mmrm’s linear Kenward-Roger variance, and a sandwich variance in SAS forces between-within degrees of freedom, so the sandwich family does the same. Multiple imputation follows PROC MI and PROC MIANALYZE, and reference-based imputation uses the multivariate-normal formulation of Carpenter, Roger and Kenward (2013). Imputation draws are seeded per draw and shared across the four reference-based assumptions, so results do not depend on the number of worker processes. Section S2 of the supplement lists the conventions.

A specification can be built from a data frame, from a fitted mmrm model, or from an ADaM basic data structure with the parameter named. One call builds the plan and one call runs it. The run returns the census as a data frame, the per-family summary, the label and the marginal flag, and the four display panels. Written to a folder, it gives a report with the figures, Word and RTF tables, a CSV census and a JSON log with the plan hash, seed and software versions. A reviewer who has the folder, the data and the recorded software environment can reproduce it.

At the design stage the simulator runs the same plan on simulated trials (Section 6).

### *3.2 Validation against the SAS reference*

We first ported the SAS programs for the motivating trial’s re-analyses (Sullivan, Hogan and Garis 2026) to R program by program and checked it cell by cell against the SAS output; that port was specific to the one trial and is not the package. We then wrote the package as a generic engine and checked it against the port on 1,248 cells across seven gates: the pre-specified fits, the specification grid, the deletions, delta-adjusted imputation, the estimator class, re-randomization with constrained longitudinal analysis, and the full submitted census (Table S4). Every deterministic cell agreed within tolerance, 1e-6 on the estimate and standard error, and every Monte Carlo cell agreed within Monte Carlo error. We checked reference-based imputation against rbmi (Gower-Page, Noci and Wolbers 2022) on its public antidepressant data with the same analysis model applied to both engines' completed data sets; the four assumptions agreed within Monte Carlo error at 100 imputations, with a largest standardized difference of 1.6. The comparison tables with every cell are held by the author. The validation vignette records the gates, and the package’s tests reproduce the public checks.

Version 0.7.4 passes R CMD check with no errors, warnings or notes on Windows, macOS and Ubuntu, release and development R, on every push. Run time is dominated by the leave-one-subject-out family, one refit per subject; the two public trials of Section 4 took 0.5 and 1.4 minutes on eight workers, and timings at larger sizes are in Section S2 of the supplement.

## ***4. Applications***

We ran the two public trials of this section through the standard stress test of Section 2.10 under ballast 0.7.3: ten families, 25 imputations per imputation family, 2,000 re-randomizations, and the greedy search for significance to five removals. The analysis we stress-test in each case is our reference analysis for the illustration; we do not claim it is the analysis the original trial pre-specified. The reports, censuses and logs are in the companion repository.

### *4.1 Duloxetine versus placebo in major depression*

The antidepressant data set distributed with rbmi (Goldstein et al. 2004, as prepared by Gower-Page, Noci and Wolbers 2022) has 172 patients randomized to drug or placebo, change from baseline in the 17-item Hamilton depression rating scale at four post-baseline visits, and monotone dropout. Our reference analysis is an MMRM of change on baseline, treatment, visit and their interaction with unstructured covariance and Satterthwaite degrees of freedom, with the contrast drug minus placebo at the last visit, where 129 of the 172 have a value. It gives -2.87 points (95% interval -5.05 to -0.69, $p = 0.010$), outside the marginal band.

The stress test produced 22 counted alternative analyses, one diagnostic refit and 171 deletions in 0.5 minutes (Figure 2). Every covariance structure, inference method, covariate set, estimator and single-patient deletion kept the result significant, and no refit left the pre-specified interval or reversed direction. The largest shift, 0.59 standard errors, came from the missing-data assumption: reference-based imputation gave -2.93 under missing at random, -2.42 under copy reference, -2.46 under copy increments in reference and -2.22 under jump to reference, with $p = 0.044$ for the last, a refit close to the threshold. We read the result as depending on no statistical decision and no single patient, and as leaning on what is assumed about the quarter of patients in each arm who left before the last visit (24% on drug, 26% on placebo). The delta-adjusted tipping point was 1.4 points on the imputed drug-arm values, about half the treatment effect, and the greedy search lost significance at five removals. The rbmi authors reach the same interpretation of these data. The complete-case refit, drawn hollow and not counted, sits at -2.83, four hundredths of a standard error from the pre-specified estimate.

We also drew the 42 crossed specifications (seven covariance structures, two covariate sets and three degrees-of-freedom methods) as a specification curve and on the swarm axis (Figures S1 and S2). None crossed 0.05 or left the interval. The specification curve shows the split by baseline adjustment; the swarm shows how far either group moved from the reference estimate (Section S3).

### *4.2 Didanosine versus zalcitabine in advanced HIV*

The aids data set distributed with JM (Abrams et al. 1994; Goldman et al. 1996; Rizopoulos 2010) has 406 patients with post-baseline data, CD4 count on the square-root scale at 2, 6, 12 and 18 months, and heavy dropout and death. Our reference analysis, with baseline CD4, prior opportunistic infection and prior zidovudine as covariates and the contrast at 12 months, gives 0.31 (SE 0.40, 95% interval -0.48 to 1.11, $p = 0.44$), a small, non-significant advantage to didanosine.

The stress test produced 25 counted alternative analyses, one diagnostic refit and 406 deletions in 1.4 minutes. No refit crossed 0.05, none of the counted refits left the pre-specified interval or reversed the sign, and the ranked deletion search reverses the sign after four removals. The label is robust.

The diagnostic refit deserves a closer look. The MMRM on complete cases gives -0.70 with a standard error of 1.45 and $p = 0.64$, outside the pre-specified interval and on the other side of zero, a shift of 2.5 pre-specified standard errors. That estimator keeps the 24 of 406 patients observed at all four visits, so its standard error is three and a half times the pre-specified one, and its own interval, -3.8 to 2.4, contains the pre-specified estimate comfortably. An earlier default of the standard plan counted this refit, and on it alone the trial was labeled fragile. We concluded that a complete-case MMRM under heavy dropout does not address the same question as the pre-specified analysis, and the standard plan now fits it, draws it and tabulates it as a diagnostic without counting it toward the label; the plan text says so, and Section S3 of the supplement gives the history. For a real trial, the plan has to say before unblinding which estimators are counted. What the plan cannot do is remove a refit once it has been seen, so the refit stays in the report.

### *4.3 The motivating trial*

We used the trial that motivated the method to check the software against its SAS analyses (Section 3.2), and took its publicly reported primary estimate as the effect in the design example (Section 6). No patient-level data from that trial appear in the tables or figures of this paper; its stress-test results are reported separately (Sullivan, Hogan and Garis 2026).

## ***5. Operating characteristics of the labels***

When we know how the trial was generated, how often do we call a significant result sensitive or fragile? We first ran trials without a planted defect, then planted four mechanisms and recorded which refits crossed alpha or left the interval. The rates belong to those designs and family sets. Section 6 shows how to calculate them for a planned trial.

We ran the operating-characteristic studies in this section under ballast 0.7.3, after settling the interval-exit rule and the diagnostic status of complete cases (Sections 2.6 and 4.2). The marginal band is a separate convention informed by Study 1.

### *5.1 Design and generator*

The simulator draws two-arm trials with a baseline covariate, AR(1) errors across visits, a treatment effect growing linearly to the last visit and missing-at-random dropout. We also simulated four departures from those assumptions: heavy-tailed errors, a residual SD that grows across visits, dropout that depends on the unobserved next value, and a treatment effect that varies with baseline. The pre-specified analysis in every study is an MMRM of change on baseline, treatment, visit and their interaction, with unstructured covariance, Satterthwaite degrees of freedom and the contrast at the last visit. Study 1 used 50 per arm and four visits, under the null and at planned power 0.5, 0.8 and 0.95, with the covariance, inference, covariate, weighting and leave-one-subject-out families, which we call the light families. Study 2 used 100 per arm and eight visits under the base design and each departure in turn. Study 3 repeated the Study 1 design under missing-at-random and informative dropout and added the reference-based and delta-adjusted families. The simulated trials had less power than we planned for at the middle powers, 0.68 against a planned 0.8 in Study 1. Table 2 gives the planned and the observed power for every cell. No refit failed to converge in 9,800 trials. Section S4 of the supplement gives the generator, the designs and the family settings in full.

### *5.2 Trials with no defect*

Figure S6 is the display on one trial from each of three Study 1 scenarios, chosen as the trial whose p-value was nearest the median of its scenario: no effect ($p = 0.52$), a mild effect (p =

0.012) and a strong effect ($p = 0.0007$), each run through the standard stress test of Section 2.10. In the no-effect panel the swarm straddles zero. In all three panels every dot stays well inside the interval. The hollow dot in each panel is the complete-case refit, drawn as a diagnostic and not counted (Section 4.2).

Among significant results in Study 1, the share labeled sensitive fell from 0.50 under the null to 0.31, 0.19 and 0.10 at planned power 0.5, 0.8 and 0.95 (Table 2, Figure S8). No counted estimate left the interval in 800 trials. The median largest shift barely changed: 0.36, 0.35, 0.36 and 0.36 pre-specified standard errors. What changed with power was how often a shift crossed alpha. Of the significant results, 52 of 61 flagged marginal were sensitive, compared with 22 of 349 not flagged. At least one refit crossed in 42% of trials with pre-specified p between 0.02 and 0.03 and 96% between 0.03 and 0.04 (Table S1). The lower edge of the default marginal band, alpha/2, is a convention informed by these results, not a validated cutoff.

The null cell of Study 1 holds ten significant trials, so we ran a 2,000-trial null run under the same design and family set, whose first 200 trials are the Study 1 null cell. The pre-specified analysis was significant in 94, a type I error of 0.047 (Monte Carlo standard error 0.005). None of the 94 was labeled fragile: no counted refit left the pre-specified interval in any of them. 62% were sensitive and 38% robust (standard error 0.05), 47% carried the marginal flag, 40% lost significance with one removal, and the median largest shift was 0.38 standard errors, the same as under a true effect. Figure S3 shows the one whose p-value was nearest 0.03. Five of its 22 counted alternatives cross 0.05 and all five stay inside the interval.

In Study 2 the sensitive share fell with power in each design. Heavy tails raised the median largest shift to about 0.5 standard errors as the deletions picked up extreme observations. In Study 3, adding the imputation families raised the sensitive share at planned power 0.8 from 0.23 to 0.41 under missing-at-random dropout and from 0.30 to 0.72 under informative dropout (Table 2, Figure S8; Section S4). Across the 6,000 trials in Studies 1–3, two significant results were labeled fragile. Under heavy tails a refit moved the estimate 2.9 standard errors without crossing alpha (pre-specified $p = 0.0008$). Under informative dropout the jump-to-reference estimate fell below the interval without reversing direction (pre-specified $p < 0.001$).

**Table 2.** Label rates among significant results and the median largest shift, by study, design and planned power. Each rate is followed by its Monte Carlo standard error in parentheses; the number of significant trials is given in the observed-power column. Planned power 0 denotes the null setting.

| Study and design | Planned power | Observed power (significant trials) | Sensitive given significant (MC SE) | Fragile given significant | Median largest shift (SE) |
|---|---|---|---|---|---|
| 1, base, 50 per arm | 0 / 0.5 / 0.8 / 0.95 | 0.05 (10) / 0.42 (83) / 0.68 (135) / 0.91 (182) | 0.50 (0.16) / 0.31 (0.05) / 0.19 (0.03) / 0.10 (0.02) | 0 / 0 / 0 / 0 | 0.36 / 0.35 / 0.36 / 0.36 |
| 2, base, 100 per arm, 8 visits | 0.8 / 0.95 | 0.66 (262) / 0.82 (328) | 0.27 (0.03) / 0.12 (0.02) | 0 / 0 | 0.38 / 0.36 |
| 2, heavy tails | 0.8 / 0.95 | 0.74 (296) / 0.90 (361) | 0.27 (0.03) / 0.14 (0.02) | 0.003 / 0 | 0.49 / 0.50 |
| 2, unequal variances (under-powered) | 0.8 / 0.95 | 0.24 (95) / 0.36 (143) | 0.29 (0.05) / 0.21 (0.03) | 0 / 0 | 0.28 / 0.28 |
| 2, MNAR dropout | 0.8 / 0.95 | 0.50 (201) / 0.72 (288) | 0.32 (0.03) / 0.25 (0.03) | 0 / 0 | 0.42 / 0.42 |
| 2, effect modification | 0.8 / 0.95 | 0.69 (277) / 0.89 (356) | 0.24 (0.03) / 0.13 (0.02) | 0 / 0 | 0.38 / 0.41 |
| 3, MAR, light families | 0.8 / 0.95 | 0.73 (146) / 0.86 (171) | 0.23 (0.03) / 0.13 (0.03) | 0 / 0 | 0.36 / 0.38 |
| 3, MAR, all families | 0.8 / 0.95 | 0.73 (146) / 0.86 (171) | 0.41 (0.04) / 0.26 (0.03) | 0 / 0 | 0.67 / 0.83 |
| 3, MNAR, light families | 0.8 / 0.95 | 0.57 (114) / 0.79 (157) | 0.30 (0.04) / 0.22 (0.03) | 0 / 0 | 0.42 / 0.44 |
| 3, MNAR, all families | 0.8 / 0.95 | 0.57 (114) / 0.79 (157) | 0.72 (0.04) / 0.54 (0.04) | 0 / 0.006 | 0.88 / 1.00 |

### *5.3 Trials with a planted defect*

We planted four mechanisms and asked whether the refit addressing each one crossed alpha or left the interval. In A, C and D there was no arm difference apart from the planted mechanism. In B we added outliers to a small true effect. We used the light families with site deletions, covariate refits and reference-based imputation; Section S5 gives the generator, family settings and pilot. Each mechanism ran at two or three sizes, 200 trials per cell, for 2,000 trials (Table 3, Figure 4).

When one site carried the effect (A: a treatment effect at one of the eight sites and none at the other seven), the fragile share among significant trials was 0.64, 0.88 and 0.93 at the three sizes, and in all 330 fragile trials the refit outside the interval was the deletion of that site. When an omitted covariate carried it (D: a baseline correlated 0.7 with the outcome left out of the model, with the active arm’s baselines raised by 0.6 or 0.9 SD), the share was 0.73 and 0.98, in all 231 trials through the refit with the baseline included. When the missing-data assumption carried it (C: the active-arm patients with the lowest outcomes removed after visit 2 and the analysis assuming missing at random), the test called the trial sensitive. With 30% of the arm removed no trial was fragile and 75% were sensitive. With 45% removed 21% were fragile, always through jump to reference or copy reference. Jump to reference pulls the estimate toward zero roughly in proportion to the share who left, so the estimate stays inside the interval unless the dropout is extreme. A missing-data defect shows on the display as the reference-based family crossing alpha with the estimate pulled toward zero.

*B: one or two influential patients.* Raising one patient’s outcome in a null trial moved the arm mean but also inflated its variance. At 25 per arm, none of 20 pilot trials was significant with shifts of 10 to 40 residual standard deviations. We therefore added one outlier to a small true effect (planned power about 0.3), using shifts of 5 and 8 standard deviations at 25 per arm, and two outliers shifted by 8 at 50 per arm. Among significant trials, none was fragile and 61% to 67% were sensitive. Deleting the planted outlier crossed alpha in only 14% to 31%; most crossings came from other deletions.

Across the 2,000 trials, no other refit left the interval. No trial was fragile in the matched Study 1 p-value bands (61 to 101 trials per band). Figure S4 shows the significant trial nearest the cell’s median p for each mechanism at the larger size; Figure S5 shows its leave-one-out p-values with the planted deletion marked where applicable.

**Table 3. Label shares among significant trials, by planted mechanism (200 trials per cell; Monte Carlo standard errors in parentheses). Size is the effect in outcome units for A (residual SD 10), the outlier shift in residual SDs for B, the share of the active arm leaving for C and the baseline shift in SDs for D. The planted refit removes the site (A) or outlier (B), changes the imputation assumption (C) or includes baseline (D). The last column gives the fragile share and number of Study 1 true-effect trials with pre-specified p between half and twice the cell’s median.**

| Cell | Size | Significant of 200 | Fragile | Sensitive | Planted refit outside interval | Planted refit crossed alpha | Any other refit outside | Study 1, no defect, at the same p |
| --- | --- | --- | --- | --- | --- | --- | --- | --- |
| A | 40 | 76 | 0.64 (0.05) | 0.34 (0.05) | 0.64 | 0.96 | 0 | 0 of 100 |
| A | 80 | 147 | 0.88 (0.03) | 0.11 (0.03) | 0.88 | 0.96 | 0 | 0 of 86 |
| A | 200 | 163 | 0.93 (0.02) | 0.06 (0.02) | 0.93 | 0.94 | 0 | 0 of 85 |
| B, 25 per arm | 5 | 74 | 0 | 0.61 (0.06) | 0 | 0.28 | 0 | 0 of 92 |
| B, 25 per arm | 8 | 71 | 0 | 0.61 (0.06) | 0 | 0.14 | 0 | 0 of 98 |
| B, 50 per arm, two outliers | 8 | 82 | 0 | 0.67 (0.05) | 0 | 0.30 | 0 | 0 of 101 |
| C | 0.30 | 83 | 0 | 0.75 | 0 | 0.73 | 0 | 0 of 87 |

| Cell | Size | Significant of 200 | Fragile | Sensitive | Planted refit outside interval | Planted refit crossed alpha | Any other refit outside | Study 1, no defect, at the same p |
| --- | --- | --- | --- | --- | --- | --- | --- | --- |
| | | | | (0.05) | | | | |
| C | 0.45 | 121 | 0.21 (0.04) | 0.77 (0.04) | 0.21 | 0.90 | 0 | 0 of 84 |
| D | 0.6 | 98 | 0.73 (0.04) | 0.26 (0.04) | 0.73 | 0.88 | 0 | 0 of 91 |
| D | 0.9 | 163 | 0.98 (0.01) | 0.02 (0.01) | 0.98 | 0.95 | 0 | 0 of 61 |

### *5.4 What the labels separate*

Can the refits tell a chance finding at $p = 0.03$ from a true effect at $p = 0.03$? No. In the extended null run, 38% of significant results were robust under the light families. What the refits can show is which decision moved the result. With an effect at one site or an omitted, imbalanced baseline covariate, every interval exit came from deleting that site or including baseline. Under selective dropout, the reference-based refits more often crossed alpha than left the interval. In a real trial we can name the refit; we do not know the mechanism the way we do in a simulation.

## *6. Robustness power at the design stage*

Conventional power is the probability that the pre-specified analysis is significant under an assumed effect and design. We define robustness power as the joint probability that it is significant and labeled robust under the planned families: no counted refit crosses alpha or leaves the interval. It is not the share robust among significant trials. We report it beside conventional power, not as a requirement for a credible result. For each sample size and effect, the simulator also gives the label rates among significant results and the chance that one patient’s removal loses significance.

**Table 4.** Power and robustness power for a simulated design modeled on a phase 3 trial in a rare disease (McDonald et al. 2026; Sullivan, Hogan and Garis 2026), with its publicly reported primary estimate as the assumed effect: effect 4.55 at the last of four visits, residual SD 10, correlation 0.6, 3% dropout per visit, heterogeneous AR(1) with Satterthwaite degrees of freedom; light families with every single-subject deletion; 100 trials per cell (ballast 0.6.0; for a significant result a reversed direction implies an exit from the interval, so the quantities shown do not depend on the label rule change in later versions). Table S3 gives the rows for 75 and 200 per arm and the null results.

| n per arm | Power | Robustness power | P(sensitive given sig.) | P(marginal given sig.) | P(one deletion loses sig. given sig.) |
| --- | --- | --- | --- | --- | --- |
| 50 | 0.55 | 0.39 | 0.29 | 0.24 | 0.18 |
| 100 | 0.84 | 0.75 | 0.11 | 0.05 | 0.04 |
| 150 | 0.96 | 0.90 | 0.06 | 0.03 | 0.02 |

At 50 per arm, if the true effect equals the assumed 4.55, the result is significant in 55% of simulated trials and both significant and robust in 39% (Table 4, Figure 3). Of the significant results, 29% are sensitive and 18% lose significance to one patient’s removal. At 150 per arm the two powers are 0.96 and 0.90. These are properties of the assumed design, not estimates of the actual trial’s power.

The two power curves answer different planning questions (Figure S7). A sponsor can read from them the sample size for a given probability of significance alone or of significance with no crossing or exit under the planned refits. The expected label rates can be written into the SAP before unblinding.

## *7. Discussion*

*What a label claims.* Robust says that no counted refit crossed alpha or left the interval, not that the treatment works. Sensitive says that a refit crossed alpha but none left the interval. Fragile says that at least one counted estimate left it. The report names the refit. None of the three labels is a test, and the share retaining significance is not a probability that the treatment works.

*What the census cannot show.* All re-analyses share the same trial. Their agreement cannot remove a bias common to the data set, their number does not increase the effective sample size, and an estimate that stays inside a wide interval has not been shown to be clinically important. A result that is robust to every re-analysis may still be a chance finding, and design, replication and prior evidence decide that.

*Limitations.* The framework handles one contrast at a time, at one visit, for a continuous endpoint analyzed by an MMRM or one of the estimators in the class. Our simulations cover two designs and four departures from them with one pre-specified model; the imputation families were studied under one dropout rate; and the behavior of the estimator families on simulated data, and of a pre-specified covariance that is wrong in a way no alternative repairs, remain to be studied. The design-stage quantity depends on the simulator’s assumptions, which are the usual ones of a power calculation. The defect study covers four mechanisms at a few sizes under one design, and the interval rule is a high bar for a missing-data defect at realistic dropout rates; low imputation counts add Monte Carlo variation near a crossing or an exit; and a shared seed makes a run reproducible without showing that a label is stable across seeds. The strictness of the sensitive label is a choice, and a plan may pre-specify a tolerance, such as ignoring crossings by group deletions, if it does so before unblinding. The label rates are specific to the simulated designs by construction, and a user obtains the rates for a planned trial from the design-stage simulator. A heavier family set crosses alpha from further away and may call for a wider marginal band, stated before the data are seen.

*Extensions.* Binary and ordinal endpoints through generalized estimating equations and generalized linear mixed models, time-to-event endpoints through the Cox model with its own families (ties, time scale, stratification, competing risks), and Bayesian analogues in which the posterior probability of benefit replaces the p-value in the crossing rule all fit the scoring and the display unchanged.

*Box. What to ask when a result is called fragile*

*1. Which re-analysis changed the result, and was it chosen before the data were seen?*

*2. Did the estimate change, or did it become less precise?*

*3. Is the new estimate still inside the original 95% interval?*

*4. Does the result depend on one patient or one site?*

*5. How large was the trial? In a small trial some re-analyses will cross 0.05 even when the treatment works.*

*Conclusion.* When a re-analysis takes a p-value from below 0.05 to above it, the estimated benefit may be nearly unchanged. The stress test reports, for each re-analysis, how far the estimate moved and whether it stayed inside the original 95% interval, and it calls a result fragile only when an estimate leaves that interval. In our simulations a trial with a real effect and about 50 patients per arm was labeled sensitive in about three of every ten significant results, and no significant result was labeled fragile. The labels do not show whether a treatment works. They show which analysis decisions a result depends on. A trial team can list the re-analyses in the analysis plan before the data are unblinded and state at the design stage how often a trial of that size is expected to be labeled sensitive. Results reported against such a list are easier to interpret than re-analyses chosen after the result is known.

### *Acknowledgments*

We thank the HOPE-3 patients and their families, the investigators, the clinical, regulatory and data management staff who supported the Biologics License Application amendment, and the authors of mmrm and rbmi.

### *Disclosure of interest*

AJS is an employee of Capricor Therapeutics, the sponsor of HOPE-3, and holds stock options in the company. The method grew out of questions raised during the public advisory committee discussion and FDA review of the deramiocel Biologics License Application. No data from any Capricor trial are used to establish the method’s behavior in this paper, and no patient-level data from any Capricor trial appear in any table or figure.

### *Funding*

This work was supported by Capricor Therapeutics, which employed the author during its preparation; no external grant was obtained.

### *Ethics statement*

The HOPE-3 trial (NCT05126758) was approved by the institutional review board at each participating site and written informed consent was obtained from every patient or legal guardian before enrollment (McDonald et al. 2026). The present work involved no new data collection and no new contact with patients; the trial data were used only to check the software against the submitted analysis, within the sponsor, under the sponsor’s data governance.

### *Declaration of generative AI use*

AJS wrote the manuscript and used Claude (Anthropic), under his direction, to help with grammar and wording. Claude was also used to write code for the R port of the SAS analyses and for the ballast package, and to compare the R output with the SAS output. Generative AI was not used to design the robustness analysis or to analyze or interpret the HOPE-3 data. All AI-assisted text and code were reviewed and tested by the author, who takes responsibility for the content. Correctness of the software does not rest on these tools: it is validated against an independent SAS reference analysis on about 1,250 cells and against rbmi (Section 3.2), and its tests run on every change.

### *Author contributions (CRediT)*

Adam J. Sullivan: conceptualization, methodology, software, validation, formal analysis, investigation, writing (original draft), writing (review and editing), visualization.

### *Data availability*

ballast 0.7.4 is on CRAN (https://CRAN.R-project.org/package=ballast, doi:10.32614/CRAN.package.ballast) and on GitHub at https://github.com/Sullivanstatistics/ballast under the MIT license, and its releases are archived on Zenodo under the concept DOI 10.5281/zenodo.23427833. The Section 4 public examples and Section 5 simulations used version 0.7.3 at commit 28be8fb, from which 0.7.4 differs only in documentation and figure formatting. The Section 6 design illustration used version 0.6.0 (Table 4). The scripts for the simulations, the design study, the public examples and the figures, with seeds, logs, per-trial rows and summary files, are in the companion repository at https://github.com/Sullivanstatistics/ballast-paper, archived on Zenodo under the concept DOI 10.5281/zenodo.23872111. The validation vignette ships with the package. The antidepressant data are distributed with rbmi and the aids data with JM. The HOPE-3 data are not available; the trial’s census and stress-test outputs are reported in the companion paper.

## *Figures*

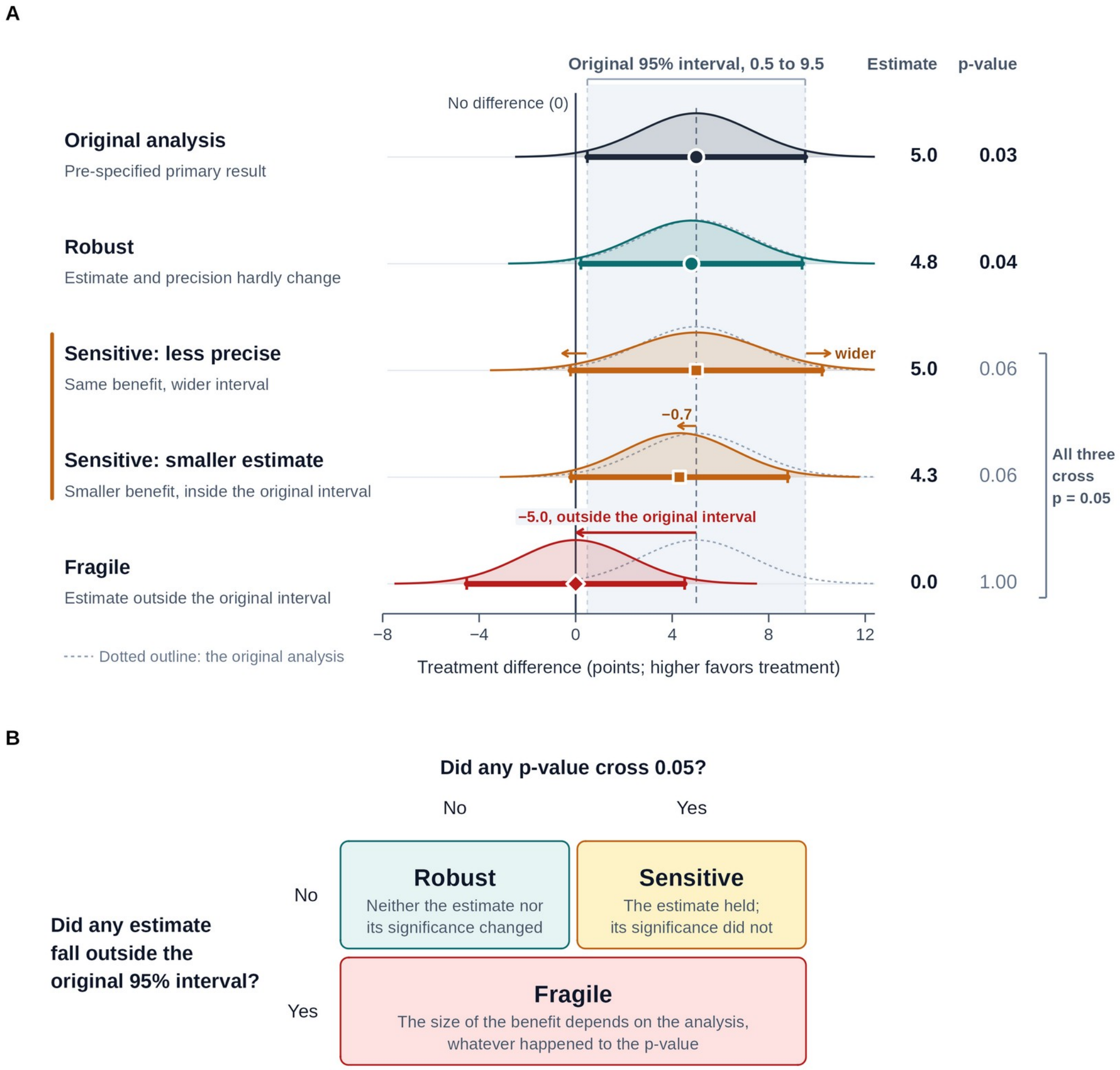

**Figure 1.** Three labels for a result under re-analysis. (A) An original analysis and four re-analyses of the same invented trial; the numbers do not come from any study. Each curve shows where an estimate lies and how precisely it is known, and the dotted outline repeats the original for comparison. The shaded band is the original 95% interval. In the robust case the estimate and its precision hardly change. In the two sensitive cases the p-value rises from 0.03 to 0.06, once because the interval widened around the same estimate and once because the estimate fell by 0.7 points; in both the estimate stays inside the band. In the fragile case the estimate falls outside the band. Three of the four re-analyses cross $p = 0.05$, so the p-value alone does not separate sensitive from fragile. (B) How a label is assigned. The labels describe the whole set of re-

analyses: one estimate outside the original interval is enough for fragile, whether or not any p-value crossed 0.05. When the original result is significant, a re-analysis that favors the other treatment is already outside the interval.

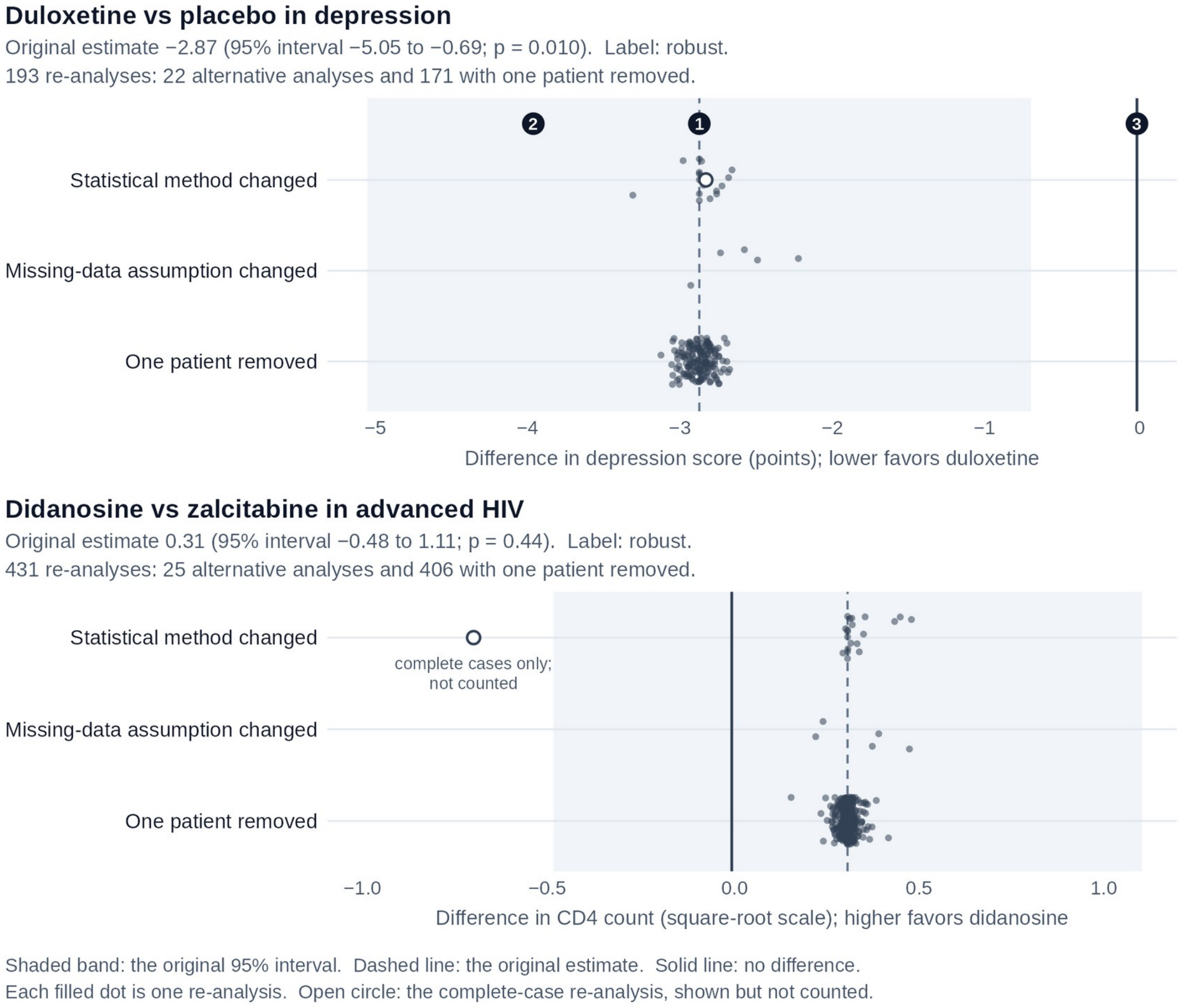

**Figure 2.** Two public trials under the standard stress test. Each dot is one re-analysis, placed at its estimate, and the rows group the dots by what was changed. In the upper panel: (1) the dashed line is the original estimate; (2) the shaded band is the original 95% interval, and a dot outside it would make the result fragile; (3) the solid line marks no difference between treatments. In the depression trial every re-analysis stays inside the band and well away from the no-difference line. In the HIV trial every re-analysis also stays inside the band, but the band includes no difference. Both results are labeled robust. The label describes how much the result depends on the analysis; it does not say the treatment works. The open circle in each panel is the analysis of complete cases only, which is shown but not counted toward the label. The depression trial has 193 re-analyses and the HIV trial 431.

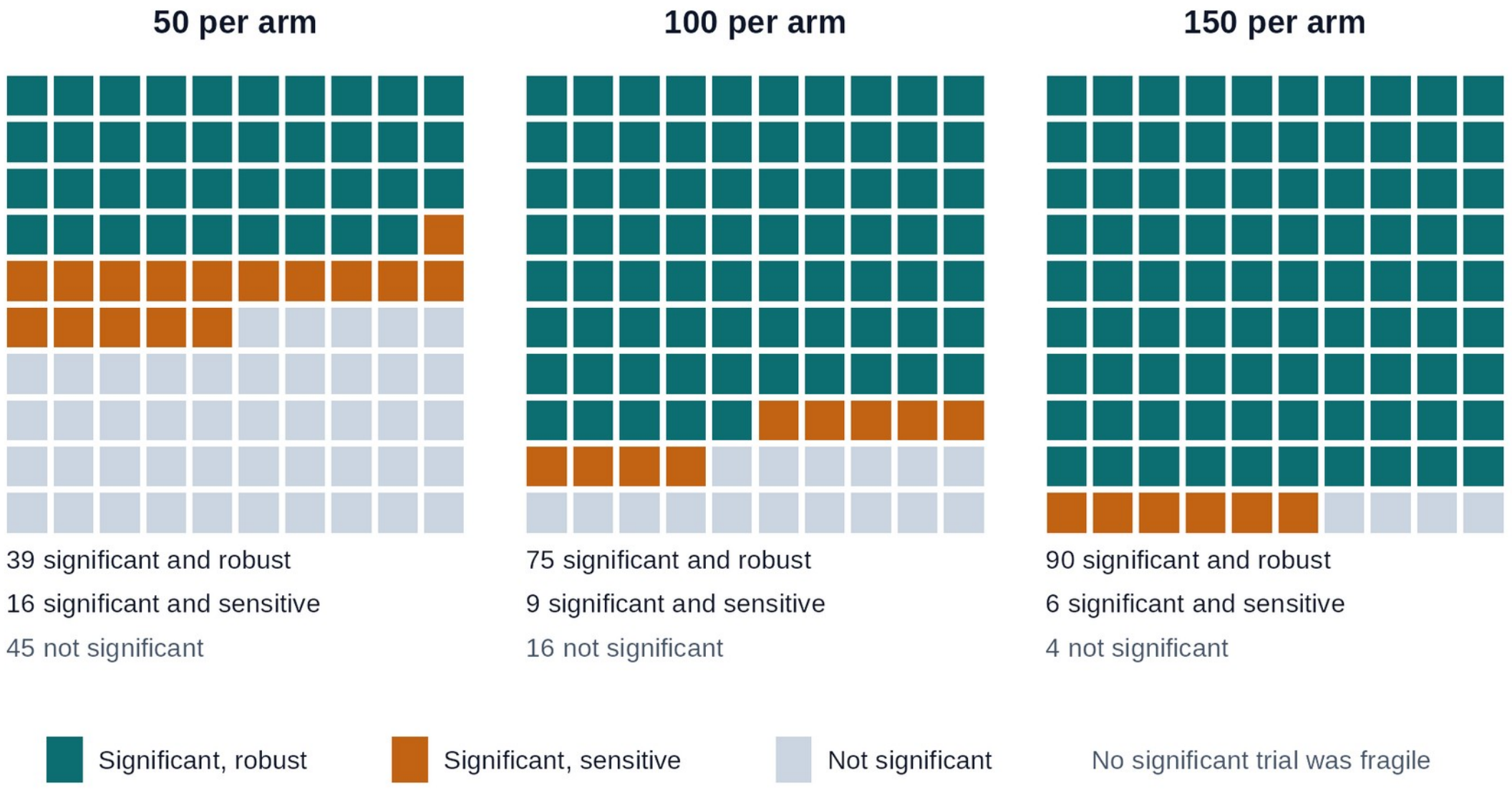

**Figure 3.** What to expect when the treatment works. Each square is one simulated trial; 100 trials were simulated at each sample size, with a true difference of 4.55 points at the last of four visits (residual standard deviation 10; other settings in Table 4). Teal: significant and robust. Orange: significant and sensitive. Gray: not significant. No significant trial was fragile. At 50 per arm, 16 of the 55 significant trials are sensitive: a re-analysis crossed 0.05 although the effect was real. The share falls as the trial grows. With 100 trials per sample size the counts will vary by a few trials from run to run.

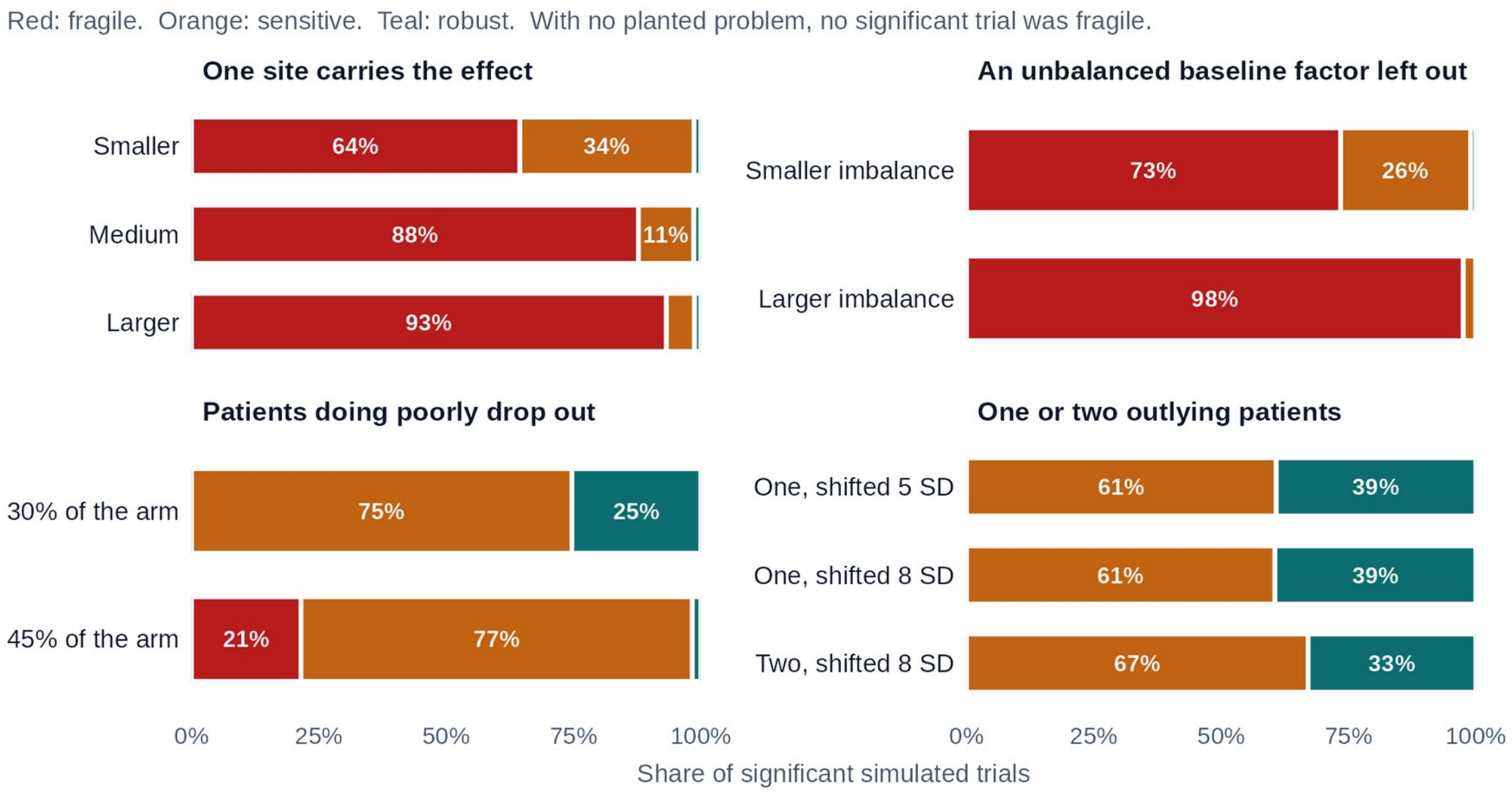

**Figure 4.** What the stress test found when a problem was planted. Each bar shows the labels given to the significant trials among 200 simulated with one planted problem; rows show increasing size of the problem. Red: fragile. Orange: sensitive. Teal: robust. When one site carried the effect, or an unbalanced baseline factor was left out of the model, most trials were labeled fragile, and the re-analysis that left the interval was the one that removed that site or added that factor. When patients doing poorly dropped out, most trials were labeled sensitive. One or two outlying patients, added to a small real effect, never produced a fragile label. With no planted problem, no significant trial was fragile. Exact settings are in Table 3.

Supplementary material: Sections S1 to S6, Tables S1 to S4 and Figures S1 to S8 are in the supplementary file. The simulation and figure scripts, seeds, per-trial rows, summaries and logs are in the companion repository (Data availability).

# Supplementary material for: Defining fragility for a pre-specified mixed model for repeated measures: a stress test and its operating characteristics

Adam J. Sullivan*

*Biostatistics, Capricor Therapeutics, San Diego, CA, USA*

*Corresponding author: Adam J. Sullivan, asullivan@capricor.com, ORCID 0000-0002-9429-3611

## *S1. Families of re-analyses: full inventory*

Section 2.2 of the paper names three families. The package provides the following, grouped by what they vary; Table 1 of the paper gives the role and counted status of each and its setting in the standard stress test.

*Model and inference.* The within-subject covariance structure (unstructured, heterogeneous and homogeneous first-order autoregressive, compound symmetry with and without heterogeneity, Toeplitz with and without heterogeneity, and, when a time variable is declared, spatial exponential on it); the degrees-of-freedom method and variance estimator (Satterthwaite, Kenward-Roger (Kenward and Roger 1997), the linear Kenward-Roger form that SAS reports, residual degrees of freedom, a sandwich variance with between-within degrees of freedom, and a jackknife sandwich); the covariate set (each covariate dropped in turn, all dropped); the weighting of the least-squares means over class covariates (equal, as SAS LSMEANS, or observed margins); and crossed grids of these choices, which are the specification curve of Simonsohn, Simmons and Nelson (2020) restricted to defensible specifications.

*Data.* Leave-one-out deletions by subject and by a grouping such as site; alternative analysis data sets, for example with a contested record restored or removed; alternative analysis populations;

re-randomization, in which the treatment labels are permuted within the randomization strata and the pre-specified model refitted, giving a p-value that does not rest on the model’s distributional assumptions; delta-adjusted multiple imputation, in which missing values are imputed by fully conditional specification and the imputed values of the active arm are shifted by a delta over a grid; reference-based multiple imputation under missing at random, jump to reference, copy reference and copy increments in reference (Carpenter, Roger and Kenward 2013); intercurrent-event strategies for named patients (treatment policy, hypothetical, while on treatment); and the contrast at every other visit.

*Estimator.* Complete cases at the contrast visit; generalized estimating equations with working independence and a cluster-robust variance; analysis of covariance at the contrast visit; MM-type robust regression; the pre-specified model with a random intercept for site; constrained longitudinal data analysis with baseline as a response; and the Wilcoxon rank-sum and van Elteren tests at the contrast visit. The report states which visits define complete-case eligibility, since requiring every visit and requiring only the contrast visit retain different patients. In the standard stress test of Section 2.10 the complete-case refit is fitted and drawn as a diagnostic but not counted (Section 4.2 of the paper).

On the deletion search of Section 2.8: the unit is a patient and the search is over the real data rather than over hypothetical reclassifications of events; the patient is removed from a longitudinal model rather than having an outcome altered; and the target can be the interval or the direction. A removal can change significance through the estimate, the standard error, or both.

### ***S2. Software conventions, R CMD check and run time***

We implemented the stress test in the R package ballast, version 0.7.4 (Sullivan 2026). Fitting uses mmrm (Sabanés Bové et al. 2024) with the conventions of SAS PROC MIXED, because the pre-specified analysis of a confirmatory trial is usually a SAS analysis and the stress test must reproduce it exactly before changing it. The SAS Kenward-Roger adjustment corresponds to mmrm’s linear Kenward-Roger variance. A sandwich variance in SAS forces between-within degrees of freedom, so the sandwich family does the same. Least-squares means weight class covariates equally and set continuous covariates at their means. The corrected Akaike criterion uses the SAS restricted-likelihood definition. Multiple imputation by fully conditional specification follows PROC MI, with the MNAR shift applied at every draw rather than once at the end, and pooling follows PROC MIANALYZE. Reference-based imputation uses the multivariate-normal formulation of Carpenter, Roger and Kenward (2013) with approximate-Bayesian parameter draws by bootstrap. The draws are seeded per draw and shared across the four reference-based assumptions, so that results do not depend on the number of worker processes and the four assumptions differ by the assumption rather than by simulation noise. Within a run, imputation i is seeded at the run seed plus i, so two runs whose seeds are fewer than m apart share imputations, and a Monte Carlo check of m imputations needs seeds at least m apart. The plotting functions draw their jitter from their own stream and leave the user’s random-number state unchanged.

Version 0.7.4 passes R CMD check with no errors, warnings or notes on Windows, macOS and Ubuntu, release and development R, on every push. Run time is dominated by the leave-one-subject-out family, one refit per subject. On six cores the covariance, inference, covariate and leave-one-out families took 5 seconds for 200 subjects at four visits, 57 seconds for 500 subjects at eight visits and 3.5 minutes for 1,000 subjects at eight visits; reference-based imputation with ten draws under two assumptions added 3, 19 and 43 seconds. The two public trials of Section 4 of the paper took 0.5 and 1.4 minutes on eight workers.

### *S3. The public trials: specification curve and complete-case history*

The same data let us put the stress test beside a specification curve (Simonsohn, Simmons and Nelson 2020). We fitted the full crossed grid of seven covariance structures, two covariate sets and three degrees-of-freedom methods, 42 specifications including the pre-specified one, and drew them twice: sorted by estimate with the specification indicators beneath, as a specification curve (Figure S1), and on the swarm axis against the pre-specified estimate and interval (Figure S2). None of the 42 crosses 0.05 (p from 0.0007 to 0.013), none leaves the interval, and the estimates run from 94.8% to 118.5% of the pre-specified value, a largest shift of 0.48 standard errors. The curve shows at once that the grid splits into two blocks of 21, with and without the baseline covariate, and that within a block the seven covariance structures move the estimate by at most 0.26 points and the three degrees-of-freedom methods do not move it at all. The swarm shows the same specifications against the pre-specified estimate and interval: all 41 alternatives cluster around the pre-specified estimate, well inside the interval, and the only decision that moves them is the covariate. The two displays are built for different questions. The specification curve treats the specifications as a population and ranks them; the swarm compares each one with the analysis that was pre-specified and asks whether it would have changed the conclusion. In a confirmatory trial the second question is the one a reviewer asks, and the stress test asks it not only of the model grid but of the data, the missing-data assumption and the estimator.

The diagnostic refit is worth a closer look. The MMRM on complete cases gives -0.70 with a standard error of 1.45 and $p = 0.64$, outside the pre-specified interval and on the other side of zero, a shift of 2.5 pre-specified standard errors. That estimator keeps the 24 of 406 patients observed at all four visits, so its standard error is three and a half times the pre-specified one, and its own interval, -3.8 to 2.4, contains the pre-specified estimate comfortably. On the swarm it is the hollow dot far to the left of a tight cluster, and the family table shows the sample it was computed on. In the HIV example of Section 4.2 of the paper, in an earlier default of the standard plan this refit was counted, and on this refit alone the trial was labeled fragile. We concluded that a complete-case MMRM under heavy dropout does not address the same question as the pre-specified analysis, and the standard plan now fits it, draws it and tabulates it as a diagnostic without counting it toward the label; the plan text says so. We report that history because it is how things have evolved, and because it shows the difference between the label and the display. The crossing is real but it is not evidence against the result. The complete-case estimate comes from 6% of the data and the interval it is compared with comes from all of it, and the display shows that at a glance. For a real trial, the plan has to say before unblinding which estimators are counted. What the plan cannot do is remove a refit once it has been seen, so the refit stays in the report.

## *S4. Simulation designs and Studies 2 and 3*

The simulator draws two-arm trials with a continuous baseline covariate (slope 0.5 on the response), multivariate errors with AR(1) correlation across visits, a treatment effect growing linearly to delta at the last visit, and dropout after each visit with a logistic probability that rises as the current observed value falls, which is missing at random. Four switches add misspecification: Student-t errors scaled to the same SD, a residual SD that grows linearly across visits, dropout that also depends on the unobserved next value, and a treatment effect that varies with baseline. The pre-specified analysis in every study is an MMRM of change on baseline, treatment, visit and their interaction, with unstructured covariance, Satterthwaite degrees of freedom and the contrast at the last visit. The generating covariance is AR(1) in every scenario, with visit-specific variances in the unequal-variance one. The unstructured model contains both, so the pre-specified analysis is not misspecified in its covariance; the covariance family offers more parsimonious structures, not a correction.

Study 1 used 50 per arm, four visits, residual SD 10, correlation 0.6 and 8% dropout per visit, with a null effect or delta set for planned power 0.5, 0.8 and 0.95; 200 trials per scenario. In the tables, planned power 0 denotes the null setting. We ran each trial through the covariance (unstructured, heterogeneous AR(1), compound symmetry), inference (Satterthwaite, linear Kenward-Roger, sandwich with between-within degrees of freedom), covariate, weighting and leave-one-subject-out families, with the greedy deletion search for loss of significance to three removals. Study 2 used 100 per arm, eight visits and about 19% cumulative dropout, at planned power 0.8 and 0.95, under the base design and each of the four departures in turn (heavy tails with three degrees of freedom; residual SD doubling from first to last visit, which we call unequal variances; dropout depending on the unobserved next value; effect modification of 0.5 per baseline SD); 400 trials per cell, 4,000 in all, and the same light family set. Study 2 has no null cells; Studies 1 and 3 carry the null behavior, since a null cell needs thousands of trials to yield enough significant ones to summarize. Study 3 used the Study 1 design under missing-at-random and informative dropout at planned power 0, 0.8 and 0.95, 200 trials per cell, and added reference-based imputation under the four assumptions (10 imputations) and a delta-adjusted tipping grid (0 to 2 times the effect, 5 imputations per shift). Each Study 3 trial got two labels, one from the light families and one from all families, and we recorded the family behind each crossing.

Our analytic sizing was optimistic at the middle powers (observed 0.68 at planned 0.8 in Study 1, 0.66 in Study 2, 0.42 at planned 0.5), and the unequal-variance scenario was under-powered because we did not rescale the effect for the larger late-visit variance (observed 0.24 and 0.36). We report results against planned power with observed power alongside, and we give the Monte Carlo standard error of each conditional rate, sqrt(p(1-p)/n) over the significant trials in the cell. No refit failed to converge in 9,800 trials.

In Study 1 the greedy search lost significance within three removals for 70% of significant null results and 16% at planned power 0.95; one removal was enough for 50%, 17%, 12% and 5% of significant results across the four powers.

Section 5.2 of the paper summarizes Studies 2 and 3 in one paragraph; this section gives the account in full, with the rates in Table 2 of the paper and Figure S8 (Figure S6 shows three example Study 1 trials with no, mild and strong effects).

Study 2 shows the same gradient under a second design and four departures from it. Pooled over the base design, heavy tails, effect modification and informative dropout, the share of significant results we labeled sensitive was 0.27 at planned power 0.8 and 0.16 at 0.95 (1,036 and 1,333 significant trials). It fell with power in every design. Informative dropout kept the highest share at both powers, 0.32 and 0.25 against 0.24 to 0.29 and 0.12 to 0.21 in the other designs, without producing fragile results. Heavy tails raised the median largest shift to about 0.5 standard errors against 0.28 to 0.42 elsewhere, which is the deletion family responding to the occasional extreme observation. The unequal-variance design has the fewest significant trials because its effect was sized under the base design; its rates carry the widest standard errors in the table. One significant result in Study 2 was labeled fragile, 1 of 296 under heavy tails at planned power 0.8: a trial with estimate 5.52 (SE 1.62, $p = 0.0008$) on which one counted refit moved the estimate 2.9 standard errors and outside the interval while no refit crossed the threshold. This trial shows that the two labels describe different things: the estimate moved and the p-value did not.

Study 3 showed where the imputation families matter. Under missing-at-random dropout of about 8% per visit, adding them raised the sensitive rate among significant results from 0.23 to 0.41 at planned power 0.8, with the reference-based refits the sole cause of the crossing in 18% of significant trials. Under informative dropout the rate rose from 0.30 to 0.72, with reference-based refits the sole cause in 41%. Jump to reference imposes the reference arm’s outcomes on patients after they drop out, so a crossing under it shows that the result depends on that assumption, not that the assumption is true. Under informative dropout the spread of the four reference-based estimates widened from 0.6 to 0.8 standard errors at planned power 0.8 and the delta-adjustment margin fell from the full effect to 0.6 of it. The model-choice families moved the estimate by at most 0.4 standard errors in every cell. One significant result in Study 3 was labeled fragile, under informative dropout at planned power 0.95: a strong true effect (estimate 11.8, SE 2.1, $p < 0.001$) whose jump-to-reference estimate of 6.5 lay below the pre-specified interval with the direction unchanged. In this trial the dropout assumption changes how large the effect is, not whether there is one, and that is what the label picked up.

**Table S1.** Study 1, light families: share of significant results labeled sensitive, by interval of the pre-specified p-value.

| Pre-specified p-value | Share sensitive |
| --- | --- |
| below 0.001 | 0.00 |
| 0.001 to 0.01 | 0.06 |
| 0.01 to 0.015 | 0.14 |
| 0.015 to 0.02 | 0.22 |

| Pre-specified p-value | Share sensitive |
| --- | --- |
| 0.02 to 0.03 | 0.42 |
| 0.03 to 0.04 | 0.96 |
| 0.04 to 0.05 | 1.00 |

**Table S2.** Study 3 at planned power 0.8: what the imputation families add, by dropout mechanism.

| Dropout | Sensitive, light families | Sensitive, all families | Reference-based refits the sole cause of the crossing | Spread of the four reference-based estimates (SE) | Delta-adjustment margin (share of the effect) |
| --- | --- | --- | --- | --- | --- |
| Missing at random | 0.23 | 0.41 | 18% | 0.6 | 1.0 |
| Informative | 0.30 | 0.72 | 41% | 0.8 | 0.6 |

### *S5. The defect study: generator, family set and pilot; design-stage null results*

The design of Section 5.3 of the paper is the package’s rare-trial simulator: 8 sites of about 12 patients, AR(1) errors with correlation 0.6 and residual SD 10, 3% dropout per visit, and the pre-specified MMRM of Section 5.1 with the contrast at visit 4. The family set is the Study 1 light set plus leave-one-site-out, the covariate family and the jump-to-reference and copy-reference refits at 25 imputations. The defect sizes were chosen on a 20-trial pilot of the pre-specified analysis alone so that the larger size was significant in at least half the trials.

*A: one site carries the effect.* A treatment effect at one of the eight sites and none at the other seven, at three sizes (median p among significant trials 0.018, 0.010 and 0.011). The sizes are large because the effect sits in one site of eight, so the arm difference is about an eighth of it, and because the carrying site’s patients inflate the active arm’s variance roughly in proportion to the square of the size; the second is why the median p is not monotone in the size. The fragile share was 0.64, 0.88 and 0.93 (standard errors 0.05, 0.03 and 0.02). In every fragile trial, 330 of 330, the refit outside the interval was the deletion of the carrying site, and that deletion also crossed alpha in 95% of the significant trials.

*D: an omitted covariate carries the effect.* A baseline correlated 0.7 with the outcome is left out of the pre-specified model, and the active arm’s baselines are raised by 0.6 or 0.9 SD to mimic an unlucky allocation. The fragile share was 0.73 and 0.98 (0.04 and 0.01), in every case through the with-baseline refit, 231 of 231.

*C: the missing-data assumption carries the effect.* In the active arm, the patients with the lowest outcomes at visits 3 and 4 are removed after visit 2, 30% or 45% of the arm, so the data that are missing are the worst data; 15% of the reference arm leave at random, and the pre-specified analysis assumes missing at random. The test calls this sensitive rather than fragile. At 30% no trial was fragile, 75% were sensitive, and the reference-based refits were among the crossing refits in 61 of the 62 sensitive trials. At 45% the fragile share was 0.21 (0.04), always through jump to reference or copy reference, and the reference-based refits crossed alpha in 90% of significant trials. Jump to reference pulls the estimate toward zero roughly in proportion to the share who left, so from a median p of 0.006 it lands near 1.5 standard errors, inside an interval whose lower limit sits near 0.7 standard errors. A missing-data defect shows on the display as the reference-based family crossing alpha with the estimate pulled toward zero; the interval rule calls it fragile only when the dropout is extreme.

Table S3 is Table 4 of the paper in full. Under the null, 2 to 5% of trials were significant at each sample size, and the few that were split between robust and sensitive; with 100 trials per cell those null summaries rest on two to five trials.

**Table S3.** Power and robustness power for the design of Table 4 of the paper, all sample sizes, with the null results (Figure S7 plots the two power curves under the assumed effect).

| n per arm | Power | Robustness power | P(sensitive given sig.) | P(marginal given sig.) | P(one deletion loses sig. given sig.) | Null: power, robustness power |
| --- | --- | --- | --- | --- | --- | --- |
| 50 | 0.55 | 0.39 | 0.29 | 0.24 | 0.18 | 0.05, 0.05 |
| 75 | 0.78 | 0.59 | 0.24 | 0.14 | 0.10 | 0.03, 0.01 |
| 100 | 0.84 | 0.75 | 0.11 | 0.05 | 0.04 | 0.05, 0.01 |
| 150 | 0.96 | 0.90 | 0.06 | 0.03 | 0.02 | 0.03, 0.01 |
| 200 | 0.99 | 0.98 | 0.01 | 0.00 | 0.00 | 0.02, 0.01 |

**Table S4.** Validation gates against the SAS reference, through the program-by-program R port. Deterministic quantities must agree within tolerance: estimate and standard error 1e-6, degrees of freedom 1e-3, p-value 1e-8, AICc 1e-4, subject and observation counts exact. Monte Carlo quantities are judged by the standardized difference against the pooled Monte Carlo standard errors, $|z| < 3$. The validation vignette gives the gate-level record.

| Gate | Comparison | Cells | Result |
| --- | --- | --- | --- |
| 1 | Pre-specified analyses, four endpoint-metric pairs; covariance panel of seven structures and three df methods | 14 | all within tolerance |
| 2 | Specification grid: five covariate sets, three covariances, two df methods, two analysis sets, five endpoint-metric pairs | 300 | all within tolerance |
| 3 | Leave-one-out by subject and by pooled site group, five endpoint-metric pairs | 553 | all within tolerance |
| 4 | Delta-adjusted multiple imputation, 13 deltas, 25 imputations | 13 | within Monte Carlo error, max $\lvert z \rvert$ 1.44 |
| 5 | Estimator class: GEE, site random intercept, complete cases, ANCOVA, MM robust regression | 5 | all within tolerance |
| 6 | Re-randomization test (20,000 permutations, two scales) and constrained longitudinal data analysis | 3 | within Monte Carlo error ($\lvert z \rvert$ 0.96, 0.46); cLDA within tolerance |

| Gate | Comparison | Cells | Result |
|---|---|---|---|
| 7 | The full submitted census of alternative analyses, reproduced through the package’s own functions | 360 | 355 within deterministic tolerances; 5 multiple-imputation refits within Monte Carlo error |
| rbmi | Reference-based imputation on the public antidepressant data, 100 imputations, both engines’ completed data under the same analysis model | 4 | MAR z = -0.76, J2R -1.21, CR 1.62, CIR -0.48 |

The gates total 1,248 comparison cells against the SAS reference, with some analyses appearing in more than one gate.

## ***S6. What changes when we refit the same contrast?***

### *A crossing and an interval exit*

Write  for the pre-specified estimate and standard error, and  for one refit, with both standard errors positive. Let , , and . The refit statistic is exactly . If  are the respective two-sided critical values, a significant reference result loses significance when , taking significance to mean . An estimate leaves the reference interval when , for a reference interval constructed at level . The first condition depends on the refit’s uncertainty; the second does not. Neither uses independence between fits. These identities apply to Wald-type contrasts, not to p-only rank or randomization tests.

### *When do two estimates stay close?*

Let the two estimates converge to . Suppose their centered errors multiplied by  are jointly asymptotically normal with variances  and covariance , with . Assume  converges in probability to . If the limits coincide, then

This follows by subtracting the two estimates and dividing by the reference standard error. The covariance matters: these are two fits to the same patients. If the limits differ by a fixed amount, instead converges to . The probability of an exit then approaches one for a bounded critical value. Different limits can reflect bias or different target quantities. Equal limits do not establish absence of bias: both fits may converge to the same wrong value. These are results for one fixed pair of regular estimators, not for the most extreme refit in a census that grows with the number of patients.

### *A two-visit example: when does a working covariance change the contrast?*

Consider independent patients in two randomized arms, with arm-specific means at each visit. Everyone has a first measurement ; the final outcome  is observed when . In arm , write  for the two marginal means. Assume a common linear conditional mean with slope :

Suppose observation is independent of  given , both arms have a positive probability of final observation, and second moments are finite. Fix the working covariance in a Gaussian repeated-measures fit, so its implied conditional slope is . With unrestricted visit means in each arm, the fitted first-visit mean is the mean of all first measurements; the conditional intercept at the final visit is fitted on completers. The fitted final mean in that arm is therefore

Let : how far the completers’ first-visit mean sits from the arm mean. Their final mean tends to , and the fit subtracts . The limiting active-minus-control contrast is therefore

With complete data both shifts are zero and every working slope gives exactly the observed final mean contrast. With dropout, a wrong slope still gives the right contrast if the shifts cancel between arms. When they do not cancel, a wrong slope can change the limiting contrast even though the target is unchanged and dropout is missing at random.

The sampling variance need not be the variance reported by the working model. Write  and . The fitted mean above is the sum of  and the observed mean of . Expanding the latter as a ratio of sample means gives the within-arm influence value with the second term zero when . If the arm allocation fractions tend to , the asymptotic variance of the centered, root- contrast is . For the covariance of two fits, use the within-arm covariance of their two influence values in the same sum. This calculation holds the slopes fixed. If covariance parameters are estimated, their estimation must also be included when it contributes at first order.

This example isolates one way misspecification can matter; it does not give limits for every covariance structure or imputation rule in the package. For a different route to bias under dropout, through the mean model rather than the working covariance, see Schuler A (2022), “Mixed models for repeated measures should include time-by-covariate interactions to assure power gains and robustness against dropout bias relative to complete-case ANCOVA” (arXiv:2108.06621v2, https://arxiv.org/abs/2108.06621v2).

## ***Supplementary figures***

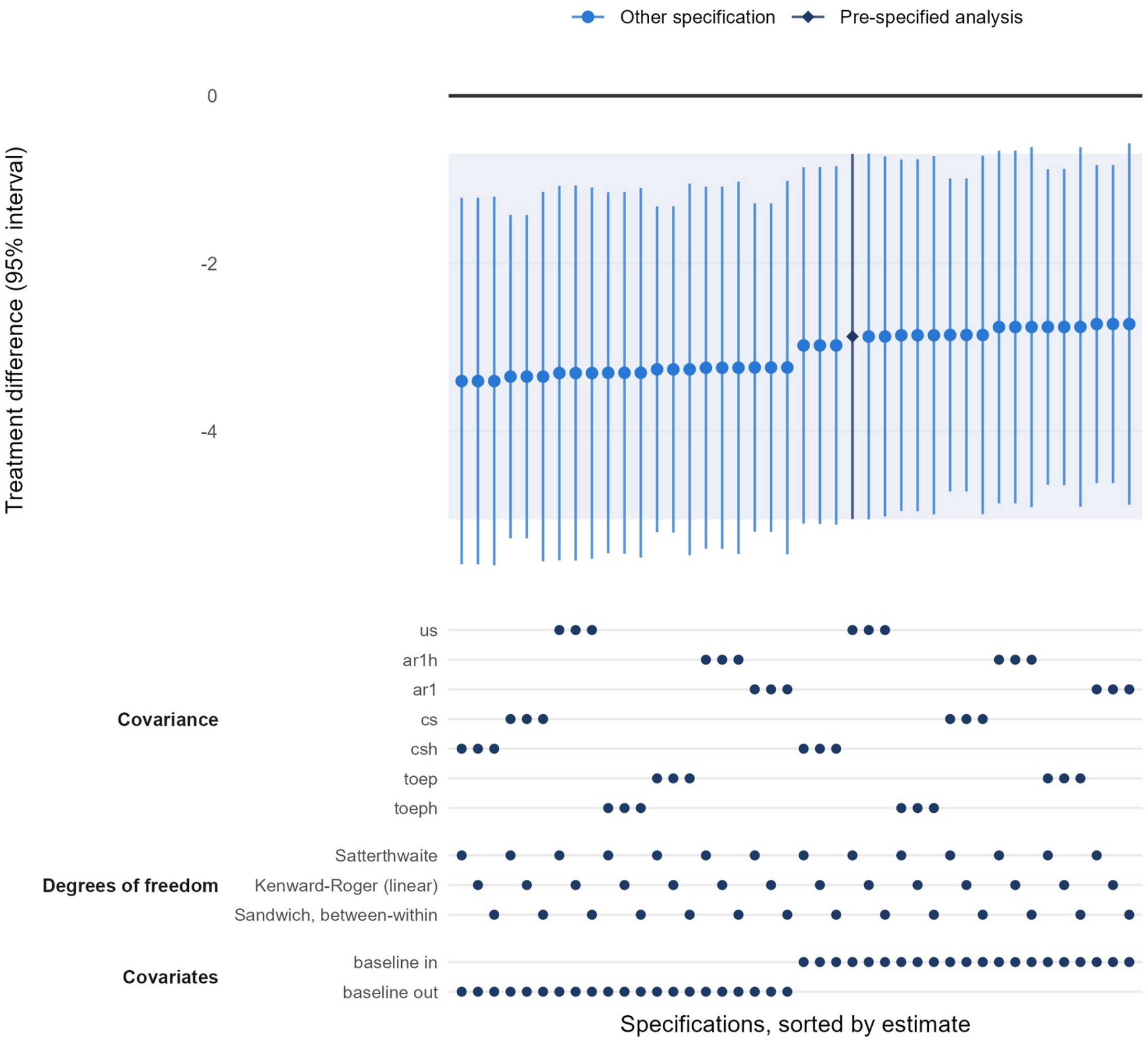

**Figure S1.** The duloxetine specification grid as a specification curve: 42 specifications sorted by estimate, with the specification indicators beneath.

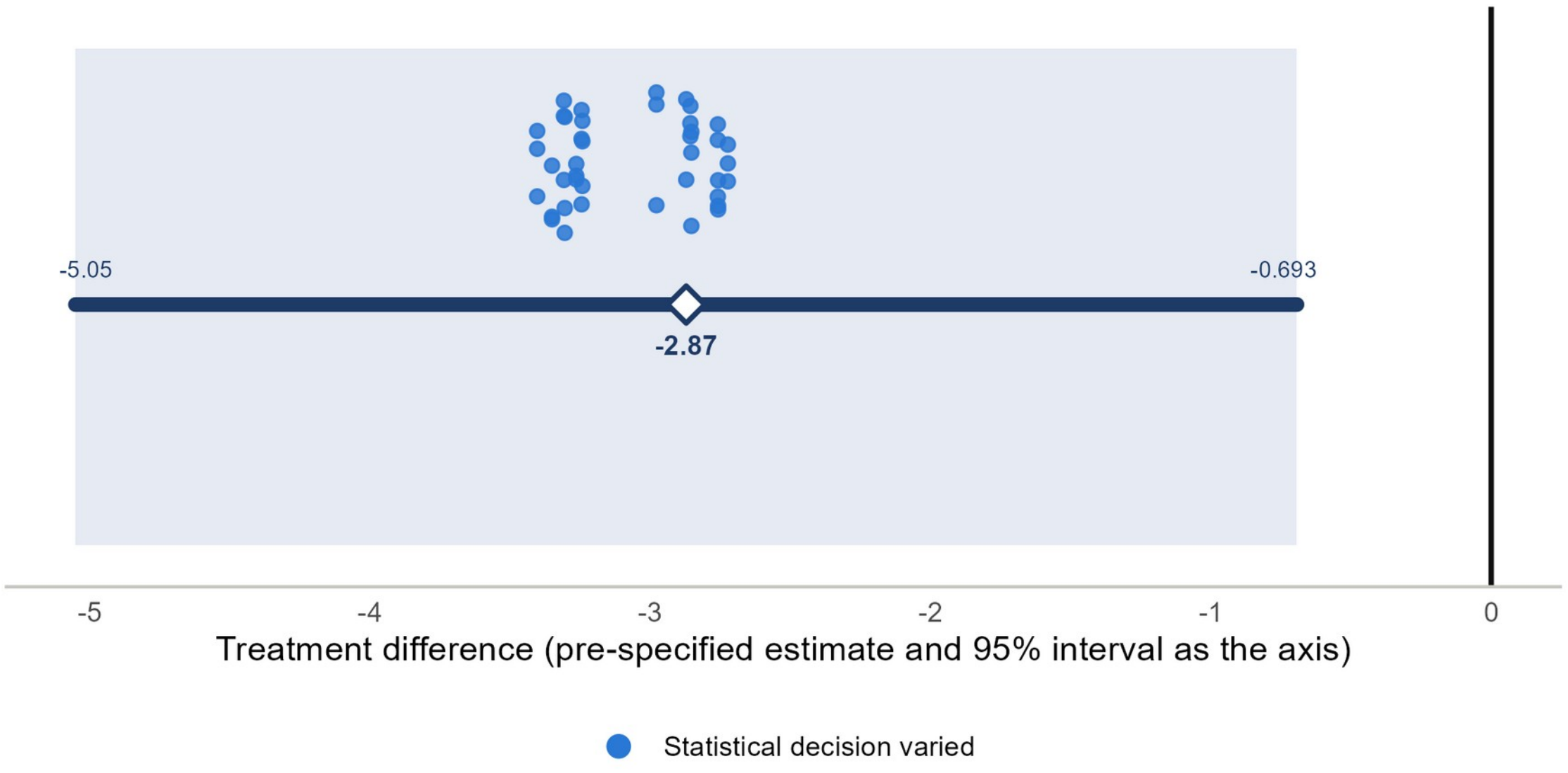

**Figure S2.** The same 41 alternatives on the swarm against the pre-specified estimate and interval.

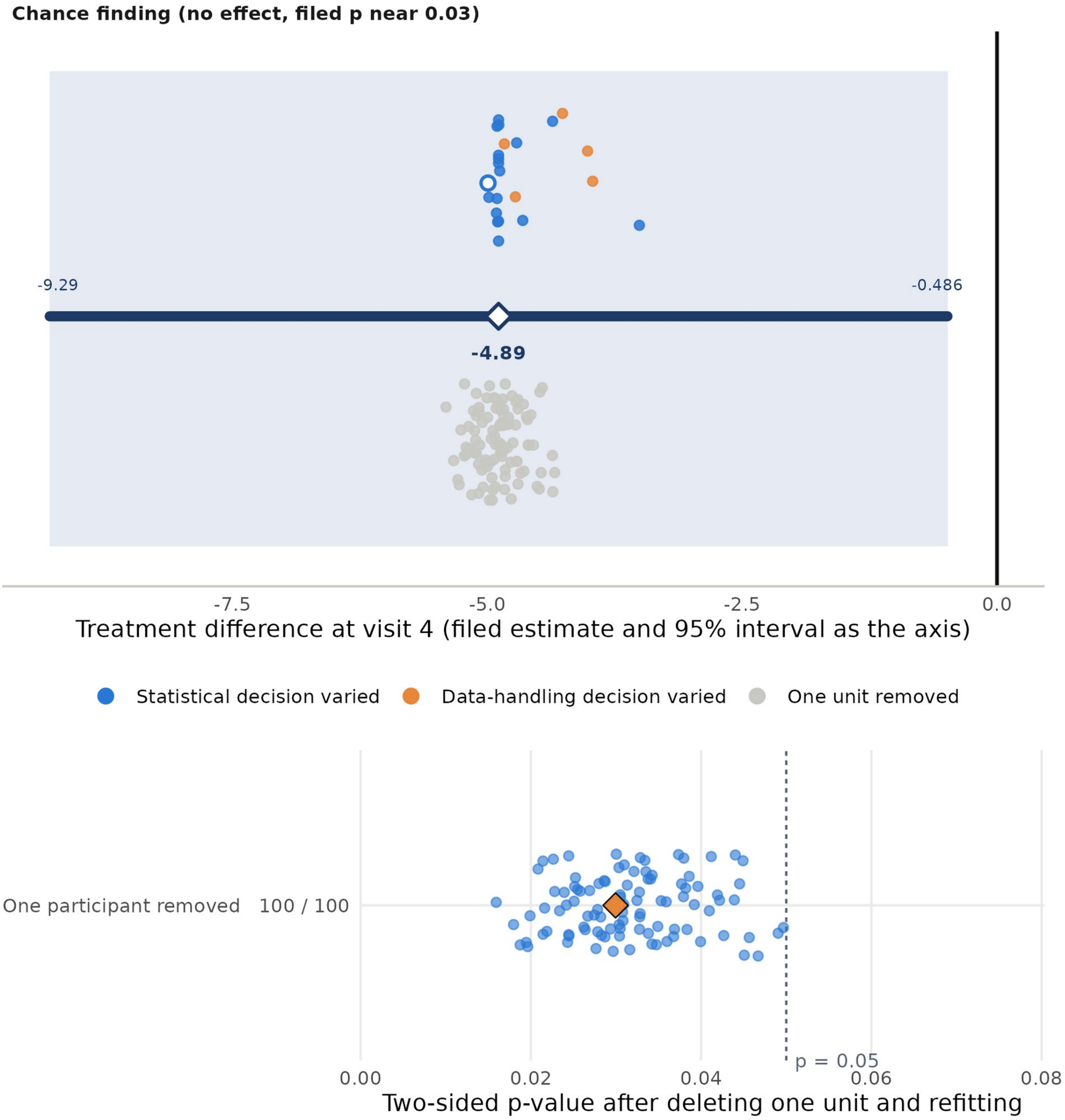

**Figure S3.** A chance finding on the display: a null trial whose pre-specified p-value was 0.030, run through the standard stress test. Top, the swarm against the pre-specified estimate and interval; bottom, the p-value after deleting each patient in turn.

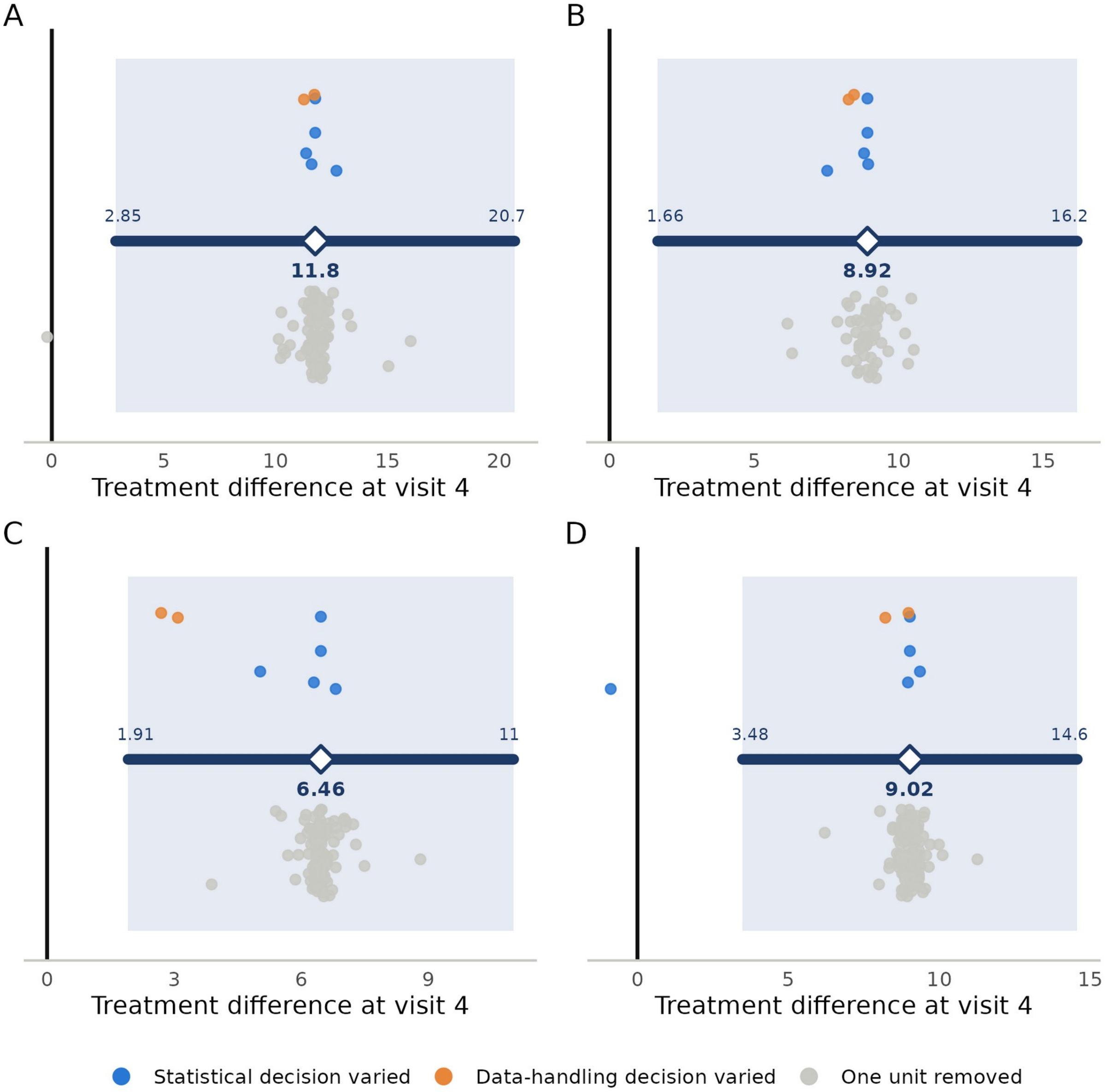

**Figure S4.** One trial from each defect mechanism of Section 5.3 at the larger defect size: A, the effect carried by one site (fragile, the site’s deletion outside the interval); B, one outlier on a small true effect (sensitive); C, outcome-dependent dropout of 45% under a missing-at-random analysis (sensitive, the reference-based refits pulled toward zero); D, an omitted baseline covariate (fragile, the with-baseline refit outside the interval). In A the carrying site’s deletion is the lone deletion dot near zero, outside the interval; in D the with-baseline refit sits at -0.9

outcome units, outside; in C the two reference-based dots sit near 3, pulled toward zero but inside; in B the outlier’s deletion cannot be told from the others.

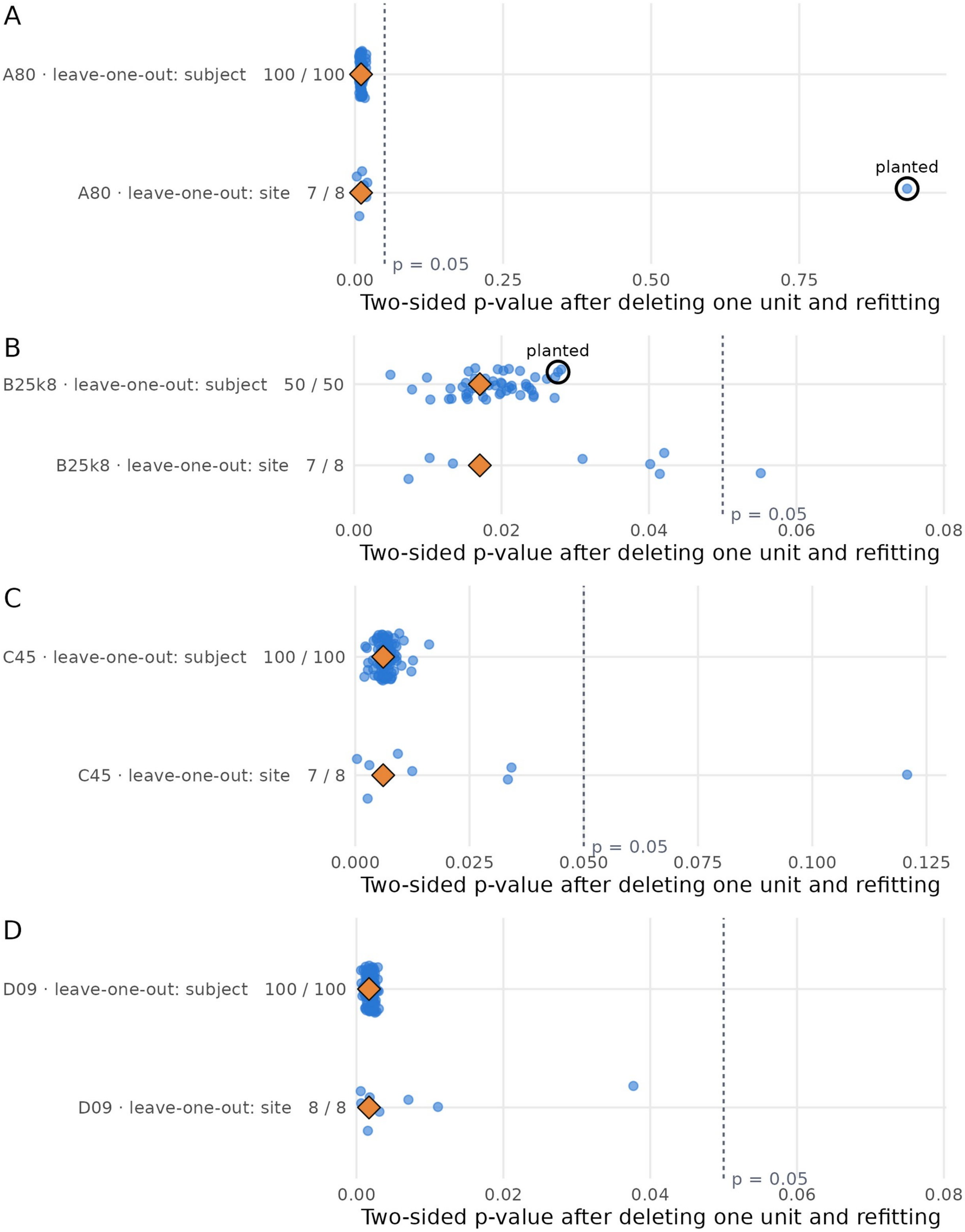

A
A80 · leave-one-out: subject 100 / 100
A80 · leave-one-out: site 7 / 8
planted
p = 0.05
0.00 0.25 0.50 0.75
Two-sided p-value after deleting one unit and refitting
B
planted
B25k8 · leave-one-out: subject 50 / 50
B25k8 · leave-one-out: site 7 / 8
p = 0.05
0.00 0.02 0.04 0.06 0.08
Two-sided p-value after deleting one unit and refitting
C
C45 · leave-one-out: subject 100 / 100
C45 · leave-one-out: site 7 / 8
p = 0.05
0.000 0.025 0.050 0.075 0.100 0.125
Two-sided p-value after deleting one unit and refitting
D
D09 · leave-one-out: subject 100 / 100
D09 · leave-one-out: site 8 / 8
p = 0.05
0.00 0.02 0.04 0.06 0.08
Two-sided p-value after deleting one unit and refitting

**Figure S5.** The leave-one-out p-values for the four trials of Figure S4, by site and by patient, with the planted deletion ringed in A (the carrying site, $p = 0.93$) and B (the outlier, $p = 0.028$). In C and D the planted refits are alternative analyses rather than deletions, and the strips show that no deletion carries the result.

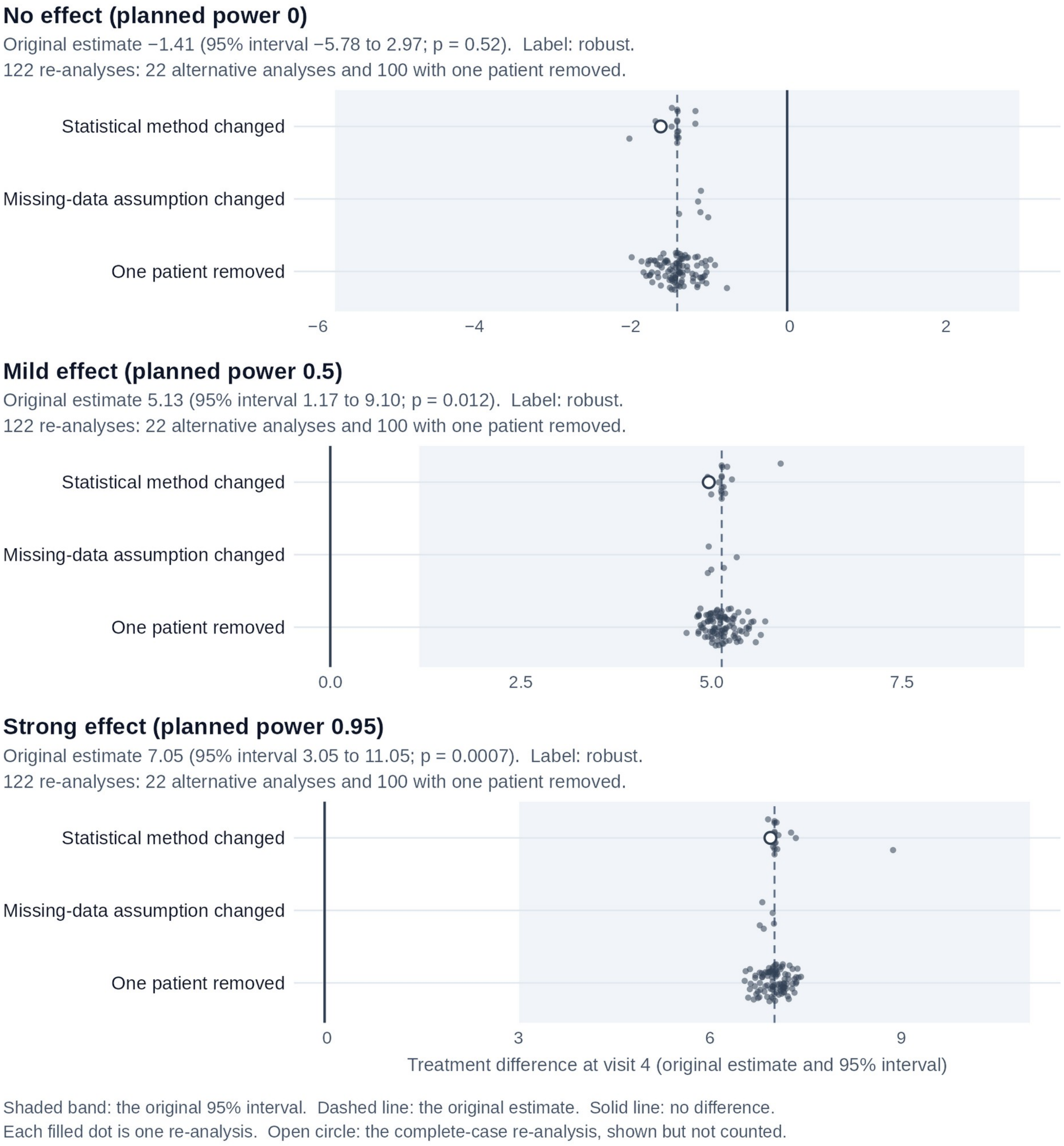

**Figure S6.** Three simulated trials from Study 1 with no effect (planned power 0, $p = 0.52$), a mild effect (planned power 0.5, $p = 0.012$) and a strong effect (planned power 0.95, $p = 0.0007$),

drawn in the layout of Figure 2 of the paper. Each panel shows the original estimate (dashed line), its 95% interval (shaded band), the no-difference line, 22 counted alternative analyses, 100 single-patient deletions, and the complete-case refit (open circle, shown as a diagnostic and not counted). All three trials are labeled robust.

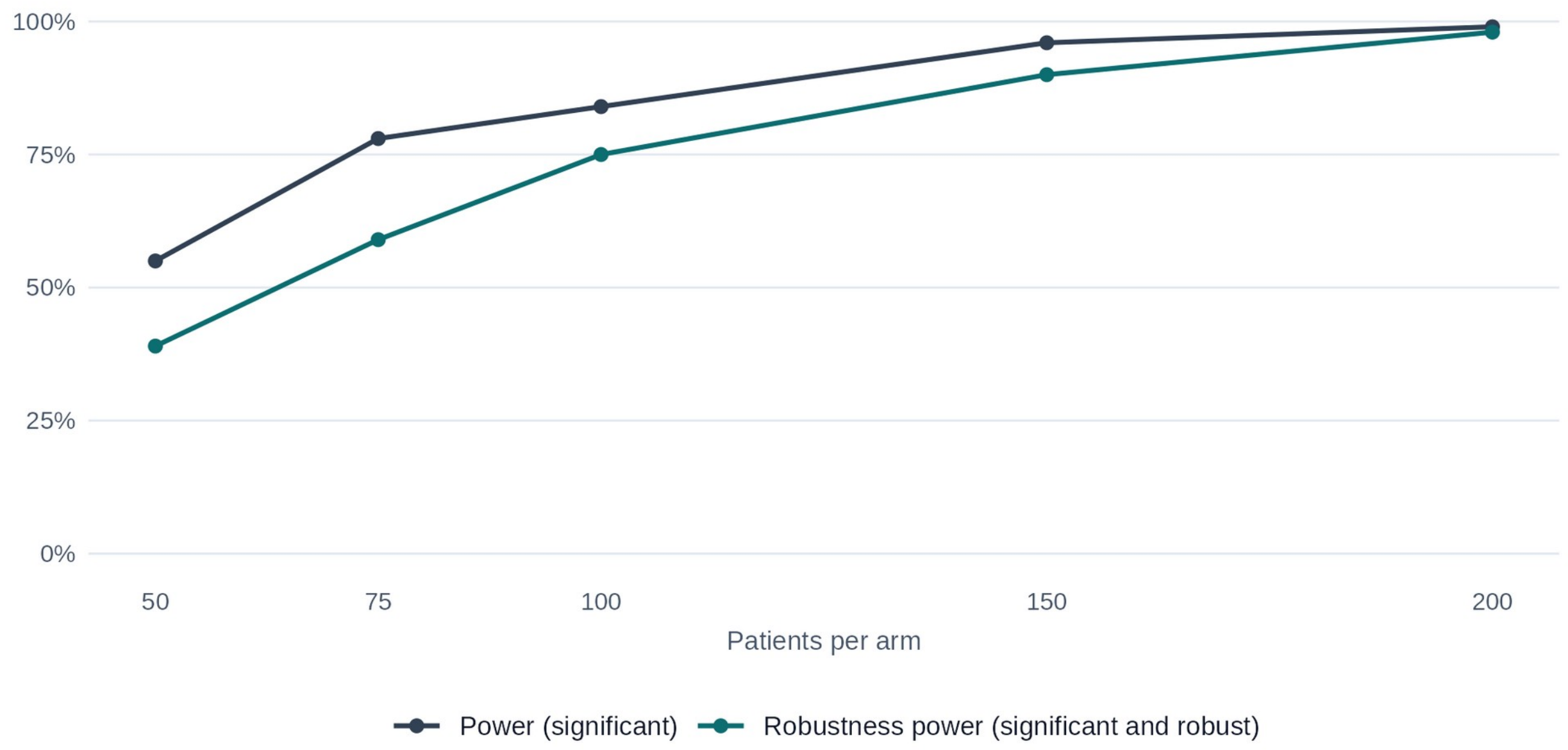

**Figure S7.** Power (slate) and robustness power (teal: significant and labeled robust) against patients per arm for the simulated design of Table 4 of the paper (100 trials per sample size; numerical values in Table S3).

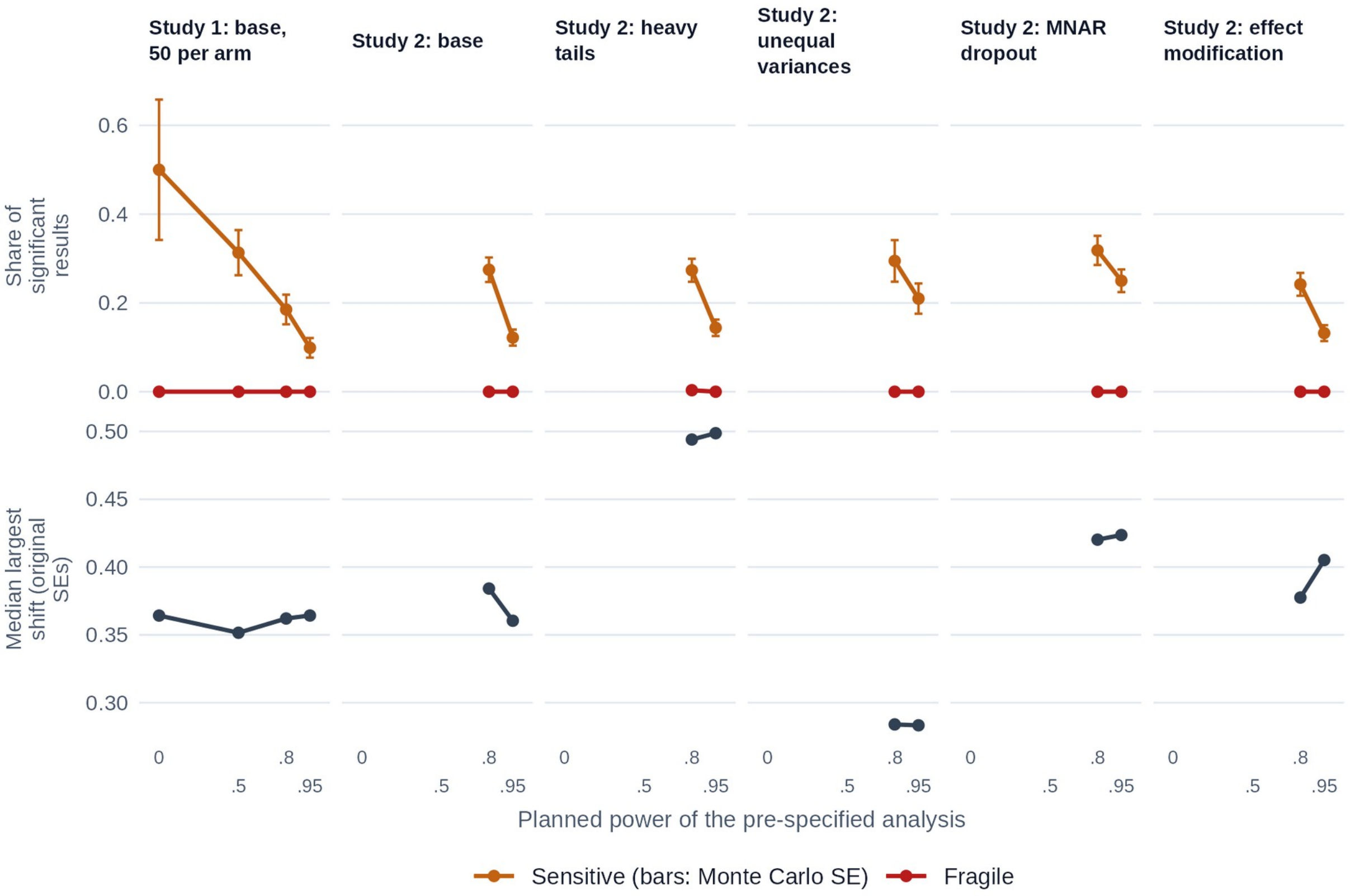

**Figure S8.** Sensitive and fragile shares among significant results, and the median largest shift in original standard errors, against planned power across Study 1 (base design) and Study 2 (base design and four departures; numerical values in Table 2 of the paper).